\documentclass[10pt,aps,prd,floatfix,twocolumn,superscriptaddress,nofootinbib,tightenlines,
longbibliography]{revtex4-2}
\usepackage{hyperref}
\usepackage{multirow}
\usepackage{comment}
\usepackage{enumitem}
\usepackage{graphicx}
\usepackage{placeins} 
\usepackage{ragged2e}
\usepackage{subcaption} 
\usepackage{dcolumn}
\usepackage{bm}
\usepackage{xcolor}
\usepackage{cancel}

\usepackage[utf8]{inputenc}
\usepackage[T1]{fontenc}
\usepackage[english,serbian]{babel}
\usepackage[OT1]{fontenc}
\usepackage{mathrsfs}
\usepackage{graphicx}
\usepackage{amssymb}
\usepackage{amsbsy}
\usepackage{latexsym}
\usepackage{mathtools}
\usepackage{titlesec}
\usepackage{amsmath}
\usepackage{amsthm}
\usepackage{color}
\usepackage[utf8]{inputenc}
\usepackage{lipsum}
\usepackage{fontenc}

\usepackage{scalerel}

\DeclareCaptionJustification{justified}{\justifying}

\usepackage{chngcntr}

\def\de{\textrm{d}}

\def\diff{\textrm{d}}

\def\dj{d\kern-0.4em\char"16\kern-0.1em}
\def \Dj {\mbox{\raise0.3ex\hbox{-}\kern-0.4em D}}

\begin{document}

\preprint{APS/123-QED}

\title{Spherical reduction of five-dimensional torsionless Chern–Simons gravity: eternal and evaporating BTZ black holes}

\author{Stefan \Dj or\dj evi\'{c}}
\affiliation{Faculty of Physics, University of Belgrade, Studentski Trg 12-16, 11000 Belgrade, Serbia}

\selectlanguage{english}

\date{\today}

\begin{abstract}
    We perform a dimensional reduction of five-dimensional $SO(4,2)$ Chern--Simons theory of gravity in the torsionless (Riemannian) sector over the 3-sphere and obtain an effective two-dimensional dilaton gravity theory. We derive the reduced field equations and show that they have two vacuum branches, one containing the static two-dimensional BTZ black hole family and the other admitting nonstatic solutions. We then couple conformal matter and include Polyakov--Liouville one-loop effects, which render the semiclassical dynamics tractable by employing the perturbative treatment in Planck's constant. Within this framework, we construct both an eternal black hole solution and a quantum-corrected model of gravitational collapse leading to an evaporating black hole. We analyze the resulting Hawking flux through a transparent AdS boundary and discuss the late-time behavior of the geometry and radiation, with emphasis on the possible end-state after evaporation. Under the endpoint continuation prescription, the evaporating solution matches a static quantum-corrected AdS$_2$ vacuum and satisfies the endpoint energy balance through first order. There is no thunderpop at that order for the massless initial state.
\end{abstract}

\maketitle

\selectlanguage{english}

\section{Introduction}

The search for a quantum theory of gravity motivates studying gravitational dynamics beyond the Einstein--Hilbert action. In the low-energy effective description of gravity, quantum fluctuations can generate terms involving higher powers of the curvature \cite{Donoghue1994EFT}. Lovelock theories and their Chern--Simons specializations provide a setting in which to investigate how higher-curvature terms affect black-hole dynamics and the backreaction of quantum matter \cite{Lovelock:1971yv,Zanelli2012}.

Chern and Simons introduced the differential forms that now bear their names in the study of characteristic classes \cite{chern-simons-1974}. Locally, curvature invariants such as Pontryagin forms can be written as exterior derivatives of Chern--Simons forms. These forms subsequently found applications across theoretical physics. Deser, Jackiw, and Templeton showed that adding Chern--Simons terms to the Maxwell and Einstein actions in three spacetime dimensions generates massive spin-one and spin-two excitations, respectively \cite{deser1982topologically}. Witten later showed how Wilson-loop observables in three-dimensional Chern--Simons gauge theory yield knot invariants, including the Jones polynomial \cite{witten1989quantum}. Chern--Simons terms also enter effective descriptions of the fractional quantum Hall effect \cite{Zanelli2012}.

Chern--Simons theory provides a gauge formulation of gravity itself. Ach\'ucarro and Townsend constructed three-dimensional AdS supergravity as a Chern--Simons theory, and Witten developed the corresponding formulation of three-dimensional Einstein gravity \cite{achucarro1986chern,witten19882}. Although the vacuum Einstein theory in three dimensions has no local propagating gravitons, its global and boundary structure is rich. Brown and Henneaux found a nontrivial central extension of the AdS$_3$ asymptotic symmetry algebra \cite{BrownHenneaux1986}. Ba\~nados, Teitelboim, and Zanelli (BTZ) then showed that the theory admits a black hole with nontrivial thermodynamics \cite{BTZ}.

Chamseddine extended the gravitational Chern--Simons construction to five and higher odd dimensions \cite{chamseddine1989topological}. In five dimensions, the first-order $SO(4,2)$ gauge formulation fixes the relative coefficients of the cosmological, Einstein--Hilbert, and Gauss--Bonnet terms \cite{Lovelock:1971yv,Zanelli2012}. The Gauss--Bonnet term contributes to the bulk equations in five dimensions, and the torsionless metric equations remain second order. The Chern--Simons tuning also gives a degenerate AdS$_5$ vacuum, about which the linearized vielbein equation vanishes identically \cite{FanChenLu2016}. The same theory admits the dimensionally continued BTZ black hole \cite{Banados:1993ur}. It thus provides a setting in which to study black-hole dynamics for a specific higher-curvature theory selected by the AdS gauge symmetry.

The independent spin connection gives the five-dimensional theory a further feature. Its field equation admits solutions with nonzero torsion and is identically satisfied in the torsionless sector. Black holes with torsion have been constructed in the bosonic theory \cite{Canfora:2007xs}, and recent work has studied the thermodynamics of torsional AdS$_5$ black holes coupled to $SU(2)$ solitons in $\mathcal{N}=4$ Chern--Simons supergravity \cite{andrianopoli2026}. Here we restrict to the torsionless sector, which retains the Gauss--Bonnet dynamics and the BTZ-type black hole. Spherical reduction then gives a setting in which to follow collapse, semiclassical backreaction, and evaporation.

Spherical reduction gives a two-dimensional metric and a dilaton that encodes the areal radius of the symmetry spheres. This reduction has been used to study scalar-field collapse in Einstein--Gauss--Bonnet gravity \cite{TavesEtAl2012}. Two-dimensional models such as Jackiw--Teitelboim and Callan--Giddings--Harvey--Strominger gravity provide tractable settings for studying black holes \cite{JT1,JT2,CGHS}. For conformal matter, the Polyakov--Liouville effective action describes the one-loop backreaction \cite{Polyakov}. The Russo--Susskind--Thorlacius and Bose--Parker--Peleg models use additional local terms to obtain exactly solvable semiclassical equations \cite{RST1,BPPcolaps}.

The Page curve describes the expected rise and subsequent fall of the fine-grained radiation entropy when a black hole formed from a pure state evaporates completely and unitarily \cite{Page_1993,Page_2013}. In the semiclassical Hawking description, entanglement of the emitted quanta with interior modes leads to continued growth of the radiation entropy \cite{Hawking1}. In models coupled to a bath, the island prescription allows regions of the gravitating spacetime to contribute to the entropy of the collected radiation \cite{AlmheiriEtAl2020PageCurve,MaldecenaJT}. Island calculations successfully reproduce the Page curve in JT gravity coupled to a bath \cite{AlmheiriEtAl2020PageCurve} and in asymptotically flat RST and BPP gravity \cite{RSTislands,BPPislands}. This approach has also been applied to eternal and evaporating black holes in the DREH model \cite{DREH1,DREH3}. The semiclassical geometries and transparent boundary conditions developed here provide a starting point for the corresponding entropy calculation in the dimensionally reduced Chern--Simons theory.

We perform a spherical reduction of torsionless five-dimensional Chern--Simons gravity on the three-sphere and obtain the resulting two-dimensional field equations. We derive the general vacuum solution, which comprises a static branch containing the BTZ black hole and a degenerate branch that admits nonstatic solutions, in agreement with the Lovelock classification at tuned couplings \cite{Zegers2005}. On the BTZ branch, we model classical gravitational collapse by matching the metric and dilaton across an ingoing null shockwave and derive the mass relation with respect to the reduced massless geometry, corresponding to AdS$_{2}$. Incorporating Polyakov--Liouville backreaction to first order in Planck's constant yields an eternal black hole in the Hartle--Hawking state. We also obtain the general static vacuum solution with vanishing flux in the Boulware state. Finally, we include quantum corrections in the classical collapse model and show that the collapse of a null shell produces an evaporating black hole.

The perturbative expansion breaks down near the endpoint of evaporation. We identify this endpoint where the apparent horizon meets the singularity, which remains fixed at the origin even after the inclusion of the quantum corrections. To determine the energy balance at the endpoint, we derive the mass--flux relation at a fixed outgoing coordinate and extend it to the outgoing ray that emanates from the endpoint. We then introduce a running parameter $\hat{\mu}$ that depends on the outgoing coordinate. Extending it to the endpoint yields $\hat{\mu}_{\mathrm{E}}=\mathcal{O}(\varepsilon)$, enabling us to match the evaporating solution to a static, quantum-corrected AdS$_2$ vacuum that describes the spacetime after the black hole fully evaporates. For a massless initial state, the outgoing junction condition predicts no thunderpop through first order. With the same prescription, the leading evaporation time scales as $\sqrt{M}$ in the large-mass limit.

\subsection{Organization}

The paper proceeds as follows. The remainder of this section briefly reviews the standard five-dimensional Chern-Simons (5DCS) theory of gravity. In Sec.~\ref{sec:dim_red_Full_5DCS}, we reduce the 5DCS action to obtain the dimensionally reduced five-dimensional Chern-Simons theory (DR5DCS). Section~\ref{Sec:Class_grav} examines the classical DR5DCS theory: we solve the vacuum equations of motion and formulate a scenario for classical gravitational collapse. We then include Polyakov-Liouville (PL) quantum corrections in Sec.~\ref{Sec:DR5DCS_q_corrs}. The main result of that section is the eternal black hole scenario described in Sec.~\ref{Sec:DR5DCS:eternal_bh}. Section~\ref{Sec:DR5DCS:evap_bh} then introduces the evaporating black hole scenario. We discuss the final states of the radiation and the geometry in Secs.~\ref{Sec:end_state_evap} and \ref{Sec:end_state_geom}, respectively. Finally, Sec.~\ref{Sec:conclusions} presents our conclusions and suggests directions for future work. The paper is supplemented by two appendices. In App.~\ref{Sec:DR5DCS:conf_diag_BTZ} we demonstrate how one computes the Penrose diagram for the BTZ black hole, while in App.~\ref{App:PL} we discuss the Polyakov-Liouville quantum corrections.
\subsection{Five-dimensional Chern-Simons theory of gravity}

Let us first introduce the five-dimensional theory of Chern-Simons gravity, following the introduction in \cite{Zbire_5DCS}. As a first step, we introduce the $SO(4,2)$ gauge connection:
\begin{equation}
    \mathcal{A}=\frac{1}{2}\Omega^{AB}J_{AB}+\frac{1}{l}E^{A}P_A, 
\end{equation}
where $J_{AB}$ and $P_A$ are generators of the $\mathfrak{so}(4,2)$ Lie algebra, satisfying:
\begin{equation}
    \begin{aligned}
        &[J_{AB},J_{CD}]=\eta_{AD}J_{BC}+\eta_{BC}J_{AD}-(C\leftrightarrow D), \\
        &[J_{AB},P_C]=\eta_{BC}P_A-\eta_{AC}P_B, \\
        &[P_A,P_B]=J_{AB}.
    \end{aligned}
\end{equation}
The parameter $l$ denotes the AdS radius. Using this gauge connection, we can then build the Chern–Simons Lagrangian, which in five dimensions takes the form:
\begin{equation}
    \begin{aligned}
        S_{\textrm{CS}}^{(5)}=-\frac{ik}{3} \int \mathrm{Tr}\Big( \mathcal{F}\wedge \mathcal{F}\wedge \mathcal{A}&-\frac{1}{2}\mathcal{F}\wedge \mathcal{A}\wedge \mathcal{A}\wedge \mathcal{A}\\
        &\hspace{-0.8cm}+\frac{1}{10}\mathcal{A}\wedge \mathcal{A}\wedge \mathcal{A}\wedge \mathcal{A}\wedge \mathcal{A}\Big),
   \end{aligned}
\end{equation}
where the trace is taken in the four-component spinor representation with $\mathrm{Tr}_{\mathrm{sym}}(J_{AB}J_{CD}P_E)=\frac{i}{2}\varepsilon_{ABCDE}$ and $\varepsilon_{01234}=+1$. After evaluating this trace, the resulting action can be written, up to a boundary term, in the following form:
\begin{widetext}
\begin{equation}
    \begin{aligned}
        S_{\textrm{CS}}^{(5)}=\frac{k}{8}\int\varepsilon_{ABCDE}&\Big(\frac{1}{l}\mathcal{R}^{AB}\wedge \mathcal{R}^{CD}\wedge E^{E}+\frac{2}{3l^{3}}\mathcal{R}^{AB}\wedge E^{C}\wedge E^{D}\wedge E^{E}+\frac{1}{5l^{5}}E^{A}\wedge E^{B}\wedge E^{C}\wedge E^{D}\wedge E^{E}\Big).\label{CSaction}
    \end{aligned}
\end{equation}
\end{widetext}
By varying the action (\ref{CSaction}), independently with respect to $E^A$ and $\Omega^{AB}$ we arrive at the following set of equations of motion:
\begin{align}
    &\varepsilon_{ABCDE}\left(l^{2}\mathcal{R}^{AB}+E^A\wedge E^B \right)\left(l^{2}\mathcal{R}^{CD} +E^C \wedge E^D  \right)=0,\nonumber\\
    &\varepsilon_{ABCDE}\mathcal{T}^A\left( l^{2}\mathcal{R}^{BC}+E^B\wedge  E^C\right)=0, \label{5Dequations}
\end{align}
These equations do not require the torsion $\mathcal{T}^A=\mathrm{d} E^A+\Omega^A_{\;\;B}\wedge E^B$ to vanish. On the other hand, the connection equation is identically satisfied when the torsion is set to zero. The vielbein equation still imposes a curvature constraint. Consequently, it is consistent to focus on the torsionless sector of the theory. This is the most common approach in studies of this class of Lovelock gravity, where Riemannian geometry is assumed from the outset. Therefore, using relations $\mathcal{R}^{AB}=\frac{1}{2}\mathcal{R}^{AB}_{\mu\nu}\diff x^\mu\wedge \diff x^\nu$, and $R_{\mu\nu\rho\sigma}=R^{AB}_{\rho\sigma}E_{A\mu}E_{B\nu}$, and setting the torsion to zero, action (\ref{CSaction}) can be rewritten as
\begin{align}\nonumber
    S_{\textrm{CS}}^{(5)}=&\frac{k}{2l^{3}}\int\diff^{5}x\sqrt{-g}\Big[\mathcal{R}+\frac{6}{l^{2}}\\&+\frac{l^{2}}{4}\big(\mathcal{R}^{2}-4\mathcal{R}^{AB}\mathcal{R}_{AB}+\mathcal{R}^{ABCD}\mathcal{R}_{ABCD}\big)\Big]. \label{rimanovski}   
\end{align}

The equations of motion in five-dimensional CS gravity differ drastically from those of general relativity, although a few parallels remain. To begin with, AdS$_5$ spacetime obeys $\mathcal{R}^{AB}=-\frac{1}{l^2}E^A\wedge E^B$ (with vanishing torsion) and thus is a solution of Eqs.~\eqref{5Dequations}. Note that the first equation in Eq.~\eqref{5Dequations} continues to hold at linear order in perturbations about AdS$_5$. In addition, CS gravity does not admit the Schwarzschild solution. A notable feature of 5D CS gravity, however, is that it allows the dimensionally continued BTZ black hole \cite{BTZ,Banados:1993ur}, described by the following metric 
\begin{equation}\label{5D_BTZ}
    \mathrm{d} s^2=-\left(\frac{r^2}{l^2}-\mu \right)\mathrm{d} t^2+\frac{\mathrm{d} r^2}{ \frac{r^2}{l^2}-\mu}+r^2\mathrm{d} \Omega_3^2,
\end{equation}
where $\mathrm{d} \Omega^2_3$ denotes the metric on the 3-sphere. It is straightforward to see that the choice $\mu=-1$ yields AdS space-time. The field Eqs.~(\ref{5Dequations}) admit solutions not only with spherical symmetry, but also with more general geometries in which $\mathrm{d} \Omega^2_3$ is replaced by an arbitrary $\mathrm{d} \Sigma_3^{2}$, where $\Sigma_3$ is any fixed manifold describing the horizon geometry \cite{DottiOlivaTroncoso2007}. As noted earlier, 5DCS gravity can in general accommodate nonzero torsion, but in this work we restrict our analysis to the torsion-free Riemannian sector.
\section{Dimensional reduction}\label{sec:dim_red_Full_5DCS}
In this subsection, we preform the dimensional reduction of the five-dimensional Chern–Simons action (\ref{rimanovski}) over $\mathbb{S}^{3}$, obtaining a two-dimensional dilaton gravity theory. We assume that the metric has a block diagonal form 
\begin{equation}
  \diff s^2=g_{\mu\nu}\diff x^\mu \diff x^\nu +\frac{1}{\lambda^{2}}e^{-2\phi}\diff \Omega^2_3,\label{Ansatz_Rim}
\end{equation}
where $\phi=\phi(x^{0},x^{1})$ is a newly introduced dilaton field, $g_{\mu\nu}=g_{\mu\nu}(x^{0},x^{1})$ is a two-dimensional metric, and $\diff \Omega^2_3=\diff \psi^2+\sin^2\psi(\diff \theta^2+\sin^2\theta\diff\varphi^2)\equiv\gamma_{ij}\diff x^{i}\diff x^{j}$ is a $\mathbb{S}^{3}$ metric. Essentially, this choice of ansatz corresponds to a reduction over 3-sphere. We use Greek indices $\mu,\nu=0,1$ for the remaining two-dimensional manifold, and Latin indices $i,j=2,3,4$ for the $\mathbb{S}^{3}$. As in the Riemannian case curvature depends only on the metric field, we can use (\ref{Ansatz_Rim}) to compute the relevant tensors in (\ref{rimanovski}). All non-zero components of the $5D$ Riemannian curvature tensor are given by:
\begin{align}
    \mathcal{R}^{\mu}_{\hspace{2mm}i\nu j}&=\frac{1}{\lambda^{2}}e^{-2\phi}\gamma_{ij}\left(\nabla_{\nu}\nabla^{\mu}\phi-\nabla_{\nu}\phi\nabla^{\mu}\phi\right),\nonumber\\
    \mathcal{R}^{i}_{\hspace{2mm}jkl}&=\left(1-\frac{1}{\lambda^{2}}e^{-2\phi}(\nabla\phi)^{2}\right)\left(\delta^{i}_{\hspace{2mm}k}\gamma_{jl}-\delta^{i}_{\hspace{2mm}l}\gamma_{jk}\right),\nonumber\\
    \mathcal{R}^{\mu}_{\hspace{2mm}\nu\rho\sigma}&=\frac{R}{2}\left(\delta^{\mu}_{\hspace{2mm}\rho}g_{\nu\sigma}-\delta^{\mu}_{\hspace{2mm}\sigma}g_{\nu\rho}\right),\label{Rimanov_tenzor}
\end{align}
where $R$ is the scalar curvature within the reduced theory. The last equation in (\ref{Rimanov_tenzor}) is a curvature identity which holds any two-dimensional metric. Using equations (\ref{Rimanov_tenzor}), non-zero components of the $5D$ Ricci tensor have the following form:
\begin{align}
    \mathcal{R}_{\mu\nu}&=\frac{1}{2}Rg_{\mu\nu}+3\left(\nabla_{\mu}\nabla_{\nu}\phi-\nabla_{\mu}\phi\nabla_{\nu}\phi\right),\nonumber\\
    \mathcal{R}_{ij}&=\frac{1}{\lambda^{2}}e^{-2\phi}\gamma_{ij}\left(\Box\phi-3(\nabla\phi)^{2}+2\lambda^{2}e^{2\phi}\right).\label{Rici_tenzor}
\end{align}
Then, using (\ref{Rimanov_tenzor}) and (\ref{Rici_tenzor}) curvature invariants are expressed as:
\begin{align}
    \mathcal{R}&=R+6\Box\phi-12(\nabla\phi)^{2}+6\lambda^{2}e^{2\phi},\label{scalar_curv}\\
    \mathcal{R}_{AB}\mathcal{R}^{AB}&=\frac{1}{2}R^{2}+3R(\Box\phi-(\nabla\phi)^{2})\label{Rici_inv}\\
    &\hspace{11mm}+9e^{2\phi}\nabla_{\mu}\nabla_{\nu}e^{-\phi}\nabla^{\mu}\nabla^{\nu}e^{-\phi}\nonumber\\
    &\hspace{11mm}+3\left(\Box\phi-3(\nabla\phi)^{2}+2\lambda^{2}e^{2\phi}\right)^{2},\nonumber\\
    \mathcal{R}_{ABCD}\mathcal{R}^{ABCD}&=R^{2}+12\left((\nabla\phi)^{2}-\lambda^{2}e^{2\phi}\right)^{2}\label{Riman_inv}\\
    &\hspace{9mm}+12e^{2\phi}\nabla_{\mu}\nabla_{\nu}e^{-\phi}\nabla^{\mu}\nabla^{\nu}e^{-\phi}.\nonumber
\end{align}
Placing formulas (\ref{scalar_curv}-\ref{Riman_inv}) for the curvature invariants into the action (\ref{rimanovski}) we get the following final expression  for the action of the dimensionally reduced theory:
\begin{widetext}
    \begin{equation}
        S_{\mathrm{red}}=\frac{k\pi^2}{(\lambda l)^3}\int \diff x^2 \sqrt{-g} e^{-3\phi}\bigg{[}R\bigg{(} 1+3(\lambda l)^2e^{2\phi}\bigg{)}+6\left((\nabla \phi)^2+\lambda^2e^{2\phi}+\frac{1}{l^2}\right)+3l^2(\nabla \phi)^2\bigg{(}\Box\phi -(\nabla\phi)^2\bigg{)}\bigg{]}+S_{\mathrm{mat}},\label{5DCS_RIMANOVSKI}
    \end{equation}
\end{widetext}
where we have supplemented the gravity action  with the matter action $S_{\mathrm{mat}}$. For this matter action we choose massless scalar field theory given by
\begin{equation}
    S_{\mathrm{mat}}=-\frac{1}{2}\int d^{2}x\sqrt{-g}\,\left(\nabla f\right)^{2}.
\end{equation}
This is a standard choice in 2D dilaton gravity models \cite{RST1,RST2,BPPcolaps,Dimred,DREH2}.
\section{Classical gravity theory}\label{Sec:Class_grav}
In this section, we examine the classical equations of motion, derive and analyze their solutions, and discuss selected thermodynamic properties of the theory governed by action (\ref{5DCS_RIMANOVSKI}). We begin by deriving the general vacuum solution. It is found that the vacuum sector exhibits two distinct branches. We demonstrate that one branch corresponds to the dimensionally-reduced BTZ black hole \cite{BTZ,Lemos:1996bq}, whereas the other branch yields a family of solutions characterized by an arbitrary function. Consequently, the solution within the first branch is analogous to the Birkhoff-type configuration, in the sense that the most general solution in this branch is static. At the end of this section, we formulate the classical gravitational collapse scenario.

Varying action (\ref{5DCS_RIMANOVSKI}) with respect to the metric and the dilaton field yields:
\begin{align}
    &\bigg{(}\mathrm{x}^{2}+1-l^{2}(\nabla\mathrm{x})^{2}\bigg{)}\bigg{[}\nabla_{\mu}\nabla_{\nu}\mathrm{x}-g_{\mu\nu}\left(\Box\mathrm{x}-\frac{\mathrm{x}}{l^{2}}\right)\bigg{]}\nonumber\\
    &\hspace{5.2cm}=-\frac{1}{6k\pi^{2}}T_{\mu\nu},\label{EoM_delta_g_mu_nu_no_torsion}\\
    &\bigg{(}\mathrm{x}^{2}+1-l^{2}\left(\nabla\mathrm{x}\right)^{2}\bigg{)}\left(\mathrm{R}+\frac{2}{l^{2}}\right)+\frac{4\mathrm{x}^{2}}{l^{2}}-4\mathrm{x}\Box\mathrm{x}\nonumber\\
    &\hspace{2.4cm}=2l^{2}\left(\nabla_{\mu}\nabla_{\nu}\mathrm{x}\nabla^{\nu}\nabla^{\mu}\mathrm{x}-\left(\Box\mathrm{x}\right)^2{}\right),\label{EoM_delta_phi_no_torsion}
\end{align}
where we have introduced the reduced dilaton field
\begin{equation}
    \mathrm{x}=\frac{1}{\lambda l}e^{-\phi}.\label{x_deff}
\end{equation}
This quantity therefore acts as the radial coordinate in the higher-dimensional theory. In two dimensions, we can similarly take $r=l\mathrm{x}$ to serve as the radial coordinate. This choice is also convenient for comparing the two-dimensional theory with the higher-dimensional one from which it is derived. The quantities $(\nabla\mathrm{x})^{2}=g^{\mu\nu}\nabla_{\mu}\mathrm{x}\nabla_{\nu}\mathrm{x}$ and $\Box\mathrm{x}=g^{\mu\nu}\nabla_{\mu}\nabla_{\nu}\mathrm{x}$ are the standard Lorentzian field invariants. In 2D spacetime, one can always choose the metric in the conformal gauge, that is,
\begin{equation}
    \mathrm{d}s^{2}=-e^{2\rho}\mathrm{d}x^{+}\mathrm{d}x^{-}.\label{Konformni_gauge}
\end{equation}
Using this ansatz, the Christoffel symbols and scalar curvature are as follows:
\begin{equation}
    \Gamma^{\pm}_{\pm\pm}=2\partial_{\pm}\rho,\hspace{5mm}R=8e^{-2\rho}\partial_{+}\partial_{-}\rho.\label{2D_Cristofel}
\end{equation}
In this gauge, for an arbitrary function $f$, the scalar quantities are given by:
\begin{equation}
    \Box f=-4e^{-2\rho}\partial_{+}\partial_{-}f,\hspace{5mm}(\nabla f)^{2}=-4e^{-2\rho}\partial_{+}f\partial_{-}f.\label{Scalar_field_scalar_invariants}
\end{equation}

In the subsequent sections we show that the first step in formulating both the eternal and the evaporating black hole solutions is to find static geometries. For that reason we first define an ansatz which is besed on the existence of a time-like Killing vector,
\begin{equation}
    \xi=\partial_{t}=\mathrm{F}^{-}(x^{-})\partial_{-}-\mathrm{F}^{+}(x^{+})\partial_{+}.\label{Killing_vector}
\end{equation}
The functions $\mathrm{F}^{\pm}$ represent the coordinate transformations from arbitrary coordinates $x^{\pm}$ to the Eddington–Finkelstein–type coordinates $\sigma^{\pm}=t\pm\sigma$, defined by the following relation:
\begin{equation}
    \frac{\mathrm{d}\sigma^{\pm}}{\mathrm{d}x^{\pm}}=\mp\frac{1}{\mathrm{F}^{\pm}}.\label{2D_dil_grav:coord_trans}
\end{equation}
Stating that the spacetime is in the Eddington-Finkelstein gauge amounts to fixing $\mathrm{F}^{+}=-1$ and $\mathrm{F}^{-}=1$. In this way, we preserve the arbitrary choice of the coordinates within the conformal gauge. The norm of $\xi$ defines the metric function $\Lambda(\mathrm{x})$ in the following way:
\begin{equation}
    \xi^{2}=\xi^{\mu}\xi_{\mu}=\mathrm{F}^{+}\mathrm{F}^{-}e^{2\rho}\equiv\Lambda(\mathrm{x}),\label{Lambda_deff}
\end{equation}
which represents the $g_{tt}$ component of the metric in the $(t,r)$ coordinates. It depends only on the dilaton field (coordinate $r$). Because $\mathrm{x}$ is a scalar field, invariance under the Killing symmetry requires only that $\xi^{\mu}\nabla_{\mu}\mathrm{x}=0$. We therefore adopt the following ansatz for its covariant derivative:
\begin{equation}
    \nabla_{\mu}\mathrm{x}=\frac{1}{l}\mathcal{D}(\mathrm{x})\varepsilon_{\mu\nu}\xi^{\nu},\label{dx_anzac}
\end{equation}
where $\mathcal{D}(\mathrm{x})$ is an additional scalar function.

We can now write the tortoise coordinate as $\sigma(\mathrm{x})=\frac{1}{2}(\sigma^{+}-\sigma^{-})=-\frac{1}{2}\left(\int\frac{\mathrm{d} x^{+}}{\mathrm{F}^{+}}+\int\frac{\mathrm{d} x^{-}}{\mathrm{F}^{-}}\right)$ and express the metric in the coordinates $(t,l\mathrm{x})$:
\begin{align}
    \frac{\sigma}{l}&=-\int\frac{\mathrm{d}\mathrm{x}}{\Lambda\mathcal{D}}=-\frac{1}{2l}\left(\int\frac{\mathrm{d} x^{+}}{\mathrm{F}^{+}}+\int\frac{\mathrm{d} x^{-}}{\mathrm{F}^{-}}\right),\label{tortuozna_koord}\\
    \mathrm{d} s^{2}&=\Lambda\mathrm{d} t^{2}-\frac{l^{2}\mathrm{dx}^{2}}{\Lambda\mathcal{D}^{2}}.\label{metrika_anzac}
\end{align}
Eq.~(\ref{tortuozna_koord}) determines how the dilaton field $\mathrm{x}=\mathrm{x}(x^{+},x^{-})$ depends on the coordinates, whereas Eq.~(\ref{metrika_anzac}) shows how the functions $\Lambda$ and $\mathcal{D}$ enter the metric. In this form, $\mathcal{D}$ can be absorbed into a new radial coordinate. In the areal coordinate $r=l\mathrm{x}$, it determines the dilaton gradient norm $l^{2}(\nabla\mathrm{x})^{2}=-\Lambda\mathcal{D}^{2}$. We use the term static ansatz for this construction throughout.
\subsection{General vacuum solution}\label{Sec:DR5DCS_gen_vac_sol}

In this subsection, we address the equations of motion (\ref{EoM_delta_g_mu_nu_no_torsion}-\ref{EoM_delta_phi_no_torsion}) in the absence of matter fields, i.e., in the regime where the energy–momentum tensor $T_{\mu\nu}$ vanishes. The metric Eq.~(\ref{EoM_delta_g_mu_nu_no_torsion}) factorizes into the product of two independent terms, thereby giving rise to two distinct branches of solutions. We begin by examining the branch defined by:
\begin{equation}
    \nabla_{\mu}\nabla_{\nu}\mathrm{x}=g_{\mu\nu}\left(\Box\mathrm{x}-\frac{\mathrm{x}}{l^{2}}\right).\label{oo1}
\end{equation}
Taking the trace of this equation yields $l^{2}\Box\mathrm{x}=2\mathrm{x}$. Combining this result with the dilaton Eq.~(\ref{EoM_delta_phi_no_torsion}) leads to the following system of differential equations in the conformal gauge (\ref{Konformni_gauge}):
\begin{align}
    &\partial_{\pm}\left(e^{-2\rho}\partial_{\pm}\mathrm{x}\right)=0\hspace{5mm}\Longrightarrow\hspace{5mm}\partial_{\pm}\mathrm{x}=\frac{1}{2l}\mathrm{F}^{\mp}e^{2\rho},\label{oo2}\\
    &l^{2}\Box\mathrm{x}=2\mathrm{x}\hspace{5mm}\Longrightarrow\hspace{5mm}\partial_{\pm}\left(\mathrm{F}^{+}\mathrm{F}^{-}e^{2\rho}+\mathrm{x}^{2}\right)=0,\label{oo3}\\
    &R+\frac{2}{l^{2}}=0.\label{oo4}
\end{align}
From Eq.~(\ref{oo2}), it follows directly that the derivatives of the dilaton field obey the static ansatz form Eq.~(\ref{dx_anzac}) with $\mathcal{D}=1$. Eq.~(\ref{oo3}) implies that the quantity $\Lambda$ is indeed static $\Lambda=-(\mathrm{x}^{2}-\mu)$, where $\mu$ denotes an integration constant. The final Eq.~(\ref{oo4}) is fulfilled automatically. Consequently, for $\mu>0$, the general solution in the first branch can be written as:
\begin{equation}
    \begin{aligned}
        \mathrm{d} s^{2}&=-(\mathrm{x}^{2}-\mu)\mathrm{d} t^{2}+\frac{l^{2}\mathrm{dx}^{2}}{\mathrm{x}^{2}-\mu},\\
        \mathrm{x}&=\begin{dcases}\sqrt{\mu}\tanh{\left[\frac{\sqrt{\mu}}{2l}\left(\int\frac{\mathrm{d} x^{+}}{\mathrm{F}^{+}}+\int\frac{\mathrm{d} x^{-}}{\mathrm{F}^{-}}\right)\right]},&\mathrm{x}<\sqrt{\mu},\\
        \sqrt{\mu}\coth{\left[\frac{\sqrt{\mu}}{2l}\left(\int\frac{\mathrm{d} x^{+}}{\mathrm{F}^{+}}+\int\frac{\mathrm{d} x^{-}}{\mathrm{F}^{-}}\right)\right]},&\mathrm{x}>\sqrt{\mu},
        \end{dcases}
    \end{aligned}\label{RI}
\end{equation}
where the second equation follows directly from the definition of the tortoise coordinate (\ref{tortuozna_koord}). The two ranges shown do not overlap and correspond to two regions of spacetime joined at a common horizon. Passing from one region to the other requires coordinates that remain regular at the horizon, such as Kruskal coordinates. For $\mu\leqslant0$, the metric in Eq.~\eqref{RI} gives the following for the dilaton field
\begin{equation*}
    \begin{aligned}
        \frac{1}{\mathrm{x}}&=\frac{1}{2l}\left(\int\frac{\mathrm{d}x^{+}}{\mathrm{F}^{+}}+\int\frac{\mathrm{d}x^{-}}{\mathrm{F}^{-}}\right), &&\mu=0,\\
        \frac{\mathrm{x}}{\sqrt{-\mu}}&=-\tan\!\left[\frac{\sqrt{-\mu}}{2l}\left(\int\frac{\mathrm{d}x^{+}}{\mathrm{F}^{+}}+\int\frac{\mathrm{d}x^{-}}{\mathrm{F}^{-}}\right)\right], &&\mu<0.
    \end{aligned}
\end{equation*}
For $\mu>0$, Eq.~\eqref{RI} gives the two-dimensional BTZ black hole solution \cite{BTZ}. It is defined by two arbitrary functions $\mathrm{F}^{\pm}$ and one constant $\mu$; in other words, we can express it as $\mathrm{RI}(\mathrm{F}^{+},\mathrm{F}^{-},\mu)$. It represents a static solution. By contrast, the $\mu=0$ solution describes the AdS$_{2}$ vacuum in a different coordinate system. Solutions with $\mu<0$ and $\mu\neq-1$ exhibit naked singularities in the five-dimensional lift and must therefore be excluded \cite{BTZ,BTZ2}. From the standpoint of the five-dimensional theory, however, it is $\mu=-1$ that corresponds to true AdS$_{5}$, while the $\mu=0$ solution has a five-dimensional scalar curvature singularity.

The second branch reduces to only one equation, namely:
\begin{equation}
    l^{2}(\nabla\mathrm{x})^{2}=\mathrm{x}^{2}+1.\label{oo5}
\end{equation}
This equation directly solves the metric equations of motion. However, with some algebraic transformation, one can verify that it also satisfies the dilaton Eq.~(\ref{EoM_delta_phi_no_torsion}). Therefore, the general vacuum solution within the second branch is given by:
\begin{equation}
    \mathrm{d}s^{2}=4l^{2}\frac{\partial_{+}\mathrm{x}\partial_{-}\mathrm{x}}{\mathrm{x}^{2}+1}\mathrm{d}x^{+}\mathrm{d}x^{-},\label{RII_general}
\end{equation}
where the dilaton field $\mathrm{x}=\mathrm{x}(x^{+},x^{-})$ can be chosen arbitrarily. Some choices of $\mathrm{x}$ are related to the residual five-dimensional gauge transformations. We therefore infer that, in this branch, the solution does not have to be static.

Upon applying the static ansatz, Eq.~(\ref{oo5}) reduces to $\mathrm{x}^{2}+1+\Lambda\mathcal{D}^{2}=0$. Since this is the sole requirement, the most general static vacuum solution in the second branch, expressed in the form defined in Eqs.~(\ref{tortuozna_koord}) and (\ref{metrika_anzac}), is given by:
\begin{equation}
    \begin{aligned}
        \mathrm{d} s^{2}&=\Lambda(\mathrm{x})\mathrm{d} t^{2}+\frac{l^{2}\mathrm{dx}^{2}}{\mathrm{x}^{2}+1},\\
        \int\frac{\mathrm{dx}}{\sqrt{-\Lambda(\mathrm{x})(\mathrm{x}^{2}+1)}}&=-\frac{1}{2l}\left(\int\frac{\mathrm{d} x^{+}}{\mathrm{F}^{+}}+\int\frac{\mathrm{d} x^{-}}{\mathrm{F}^{-}}\right),
    \end{aligned}\label{RII}
\end{equation}
where the square-root sign corresponds to $\mathcal{D}>0$. Thus, the most general static solution within this sector can be written as $\mathrm{RII}(\mathrm{F}^{+},\mathrm{F}^{-},\Lambda(\mathrm{x}))$, where the functions $\mathrm{F}^{\pm}$ are arbitrary and encode the coordinate transformations, and $\Lambda=\Lambda(\mathrm{x})$ is an arbitrary function of the dilaton field.

One can readily verify that both solutions RI (\ref{RI}) and RII (\ref{RII_general}) fulfill the five-dimensional Chern-Simons equations of motion (\ref{5Dequations}). The first branch with $\mu>0$ represents a dimensionally reduced BTZ black hole \cite{Lemos:1996bq}. The event horizon is determined by $\mathrm{x}_{H}=\sqrt{\mu}$. It is linked to the mass of the black hole—on which we will elaborate later—as well as to the surface gravity and, in turn, to the black hole’s temperature:

\begin{equation}
    \kappa=\frac{1}{2l}\bigg{|}\mathcal{D}\frac{\mathrm{d}\Lambda}{\mathrm{dx}}\bigg{|}_{H}=\frac{\sqrt{\mu}}{l}.\label{surface_garivity_deff}
\end{equation}

\subsection{General static equations of motion}

Let us first examine the metric Eq.~(\ref{EoM_delta_g_mu_nu_no_torsion}). By inserting the ansatz (\ref{Lambda_deff}), (\ref{dx_anzac}), we obtain:
\begin{align}
    &\bigg{(}\mathrm{x}^{2}+1+\Lambda\mathcal{D}^{2}\bigg{)}\Lambda^{2}\mathcal{D}\frac{\mathrm{d}\mathcal{D}}{\mathrm{d}\mathrm{x}}=-\frac{2l^{2}}{3k\pi^{2}}\mathrm{F}^{\pm2}T_{\pm\pm},\label{pmpm_j_na_no_torsion}\\
    &\bigg{(}\mathrm{x}^{2}+1+\Lambda\mathcal{D}^{2}\bigg{)}\left(\mathcal{D}\frac{\mathrm{d}}{\mathrm{d}\mathrm{x}}\left(\Lambda\mathcal{D}\right)+2\mathrm{x}\right)=-\frac{l^{2}}{6k\pi^{2}}T,\label{trag_j_na_no_torsion}
\end{align}
where $T$ is the trace of the energy-momentum tensor. Next, the dilaton field  Eq.~(\ref{EoM_delta_phi_no_torsion}) reduces to:
\begin{align}
    \left(\mathrm{x}^{2}+1+\Lambda\mathcal{D}^{2}\right)\left[\mathcal{D}\frac{\de}{\de\mathrm{x}}\left(\mathcal{D}\frac{\de\Lambda}{\mathrm{dx}}\right)+2\right]+4\mathrm{x}^{2}\nonumber\\
    +4\mathrm{x}\mathcal{D}\frac{\de\left(\Lambda\mathcal{D}\right)}{\mathrm{dx}}+\mathcal{D}^{2}\frac{\de\Lambda}{\mathrm{dx}}\frac{\de\left(\Lambda\mathcal{D}^{2}\right)}{\mathrm{dx}}=0.\label{phi_j_na_no_torsion}
\end{align}
By differentiating Eq.~\eqref{pmpm_j_na_no_torsion} with respect to $\mathrm{x}$, subtracting $\Lambda$ times the derivative of Eq.~\eqref{trag_j_na_no_torsion}, and using Eq.~\eqref{phi_j_na_no_torsion}, we obtain the following condition for the EMT components:
\begin{equation}
    \frac{\de}{\mathrm{dx}}\left(4\mathrm{F}^{\pm2}T_{\pm\pm}\right)=\Lambda\frac{\de T}{\mathrm{dx}}.\label{EMT_condition_no_torsion}
\end{equation}
This equation expresses the conservation law for the Riemannian EMT of the matter fields, namely $\nabla_{\mu}T^{\mu\nu}=0$.

It is possible to eliminate $\mathcal{D}$ from Eqs.~(\ref{pmpm_j_na_no_torsion}-\ref{phi_j_na_no_torsion}) and derive one second-order differential equation for the metric function $\Lambda$. However, this equation cannot, in general, be solved exactly for arbitrary matter fields, even in the particular case where the EMT is traceless. For this reason, we do not present it here. When the matter is comprised of the massless real scalar fields, the EMT is traceless and therefore satisfies 
\begin{equation}
    4\mathrm{F}^{\pm2}T_{\pm\pm}=\text{const.}
\end{equation}
\subsection{Classical collapse scenario}\label{Sec:DR5DCS_class_collapse}

Here, we investigate the classical collapse scenario. The collapse scenario mirrors the one introduced in \cite{DREH2}. Its five-dimensional lift is the thin-shell specialization of the dimensionally continued Vaidya solution \cite{NozawaMaeda2006}. The matter fields are incorporated as an ingoing shockwave of massless particles along the $x^{+}=x^{+}_{0}$ hypersurface, with the EMT
\begin{equation}
    T_{++}=-\frac{M}{F^{+}(x^{+}_{0})}\delta(x^{+}-x^{+}_{0}),\hspace{2mm}T_{--}=T_{+-}=0.
\end{equation} 
This shockwave divides the spacetime into two distinct regions. Subsequently, one has to join these regions smoothly by imposing the continuity conditions for the metric and the  dilaton field.

We start by rewriting the "$++$" equation of motion (\ref{EoM_delta_g_mu_nu_no_torsion}) in a more suitable form:
\begin{equation}
    \begin{aligned}
        \left(\mathrm{x}^{2}+1-l^{2}\left(\nabla\mathrm{x}\right)^{2}\right)&\partial_{+}\left(e^{-2\rho}\partial_{+}\mathrm{x}\right)\\
        &=\frac{M}{6k\pi^{2}\mathrm{F}^{+}}\delta\left(x^{+}-x^{+}_{0}\right)e^{-2\rho}.
    \end{aligned}\label{Jnt_1}
\end{equation}
Next, we integrate Eq.~(\ref{Jnt_1}) with respect to the $x^{+}$ coordinate over the interval from $x^{+}_{0}-\epsilon$ to $x^{+}_{0}+\epsilon$, and then take the limit $\epsilon\to0$. We assume that $\mathrm{x}$, $\partial_{-}\mathrm{x}$, $\rho$ and $\partial_{-}\rho$ are continuous functions, whereas $\partial_{+}\mathrm{x}$, $\partial_{+}\rho$, $\partial_{+}\partial_{-}\mathrm{x}$, and $\partial_{+}\partial_{-}\rho$ are allowed to exhibit discontinuities across the hypersurface $x^{+}=x^{+}_{0}$. Under these conditions, the integration yields:
\begin{equation}
    \left(\mathrm{x}^{2}+1-\frac{1}{2}l^{2}\left(\nabla\mathrm{x}\right)^{2}\right)\partial_{+}\mathrm{x}\bigg{|}^{>}_{<}=\frac{M}{6k\pi^{2}\mathrm{F}^{+}}\bigg{|}_{x^{+}=x^{+}_{0}},\label{Jnt_2}
\end{equation}
where "$>$" ("$<$") corresponds to the region of the spacetime where $x^{+}>x^{+}_{0}$ ($x^{+}<x^{+}_{0}$). Using the static ansatz (\ref{Lambda_deff}) and (\ref{dx_anzac}), Eq.~(\ref{Jnt_2}) becomes:
\begin{equation}
    \left(\mathrm{x}^{2}+1+\frac{1}{2}\Lambda\mathcal{D}^{2}\right)\Lambda\mathcal{D}\bigg{|}^{>}_{<}=\frac{Ml}{3k\pi^{2}}.\label{Jnt_3}
\end{equation}
We now continuously connect two solutions $\mathrm{RI}(\mathrm{F}^{+}_{\mathrm{I}},\mathrm{F}^{-}_{\mathrm{I}},\mu_{\mathrm{I}})$ and $\mathrm{RI}(\mathrm{F}^{+}_{\mathrm{II}},\mathrm{F}^{-}_{\mathrm{II}},\mu_{\mathrm{II}})$. Upon inserting the expression (\ref{RI}) into Eq.~(\ref{Jnt_3}), the latter simplifies to:
\begin{equation}
    \mu_{\mathrm{II}}\left(\mu_{\mathrm{II}}+2\right)-\mu_{\mathrm{I}}\left(\mu_{\mathrm{I}}+2\right)=\frac{2Ml}{3k\pi^{2}}.\label{Jnt_4_mu_skok}
\end{equation}
Requiring the continuity of metric gives the jump in $\mathrm{F}^{-}$ coordinate transformation:
\begin{equation}
    \frac{\mathrm{F}^{+}\mathrm{F}^{-}_{\mathrm{II}}e^{2\rho}}{\mathrm{F}^{+}\mathrm{F}^{-}_{\mathrm{I}}e^{2\rho}}=\frac{\mathrm{F}^{-}_{\mathrm{II}}}{\mathrm{F}^{-}_{\mathrm{I}}}=\frac{\mathrm{x}^{2}-\mu_{\mathrm{II}}}{\mathrm{x}^{2}-\mu_{\mathrm{I}}}\bigg{|}_{x^{+}=x^{+}_{0}}.\label{Jnt_5_F^-_skok}
\end{equation}
Finally, one has to verify whether the continuity condition for the dilaton field holds.  Eq.~\eqref{Jnt_4_mu_skok} implies $\mu_{\mathrm{II}}>\mu_{\mathrm{I}}$, therefore, we must distinguish three separate cases: $0<\mathrm{x}<\sqrt{\mu_{\mathrm{I}}}$, $\sqrt{\mu_{\mathrm{I}}}<\mathrm{x}<\sqrt{\mu_{\mathrm{II}}}$, and $\mathrm{x}>\sqrt{\mu_{\mathrm{II}}}$. These intervals correspond to two coordinate charts that together form the atlas of the BTZ solution (\ref{RI}) in both spacetime regions. Thus, we obtain:
\begin{equation}
    \sqrt{\frac{\mu_{\mathrm{I}}}{\mu_{\mathrm{II}}}}=\begin{dcases}\frac{\tanh{\left(\frac{\sqrt{\mu_{\mathrm{II}}}}{2l}\left(\sigma^{+}_{0}-\hat{\sigma}^{-}\right)\right)}}{\tanh{\left(\frac{\sqrt{\mu_{\mathrm{I}}}}{2l}\left(\sigma^{+}_{0}-\sigma^{-}\right)\right)}}, &0<\mathrm{x}<\sqrt{\mu_{\mathrm{I}}},\\
    \frac{\tanh{\left(\frac{\sqrt{\mu_{\mathrm{II}}}}{2l}\left(\sigma^{+}_{0}-\hat{\sigma}^{-}\right)\right)}}{\coth{\left(\frac{\sqrt{\mu_{\mathrm{I}}}}{2l}\left(\sigma^{+}_{0}-\sigma^{-}\right)\right)}}, &\sqrt{\mu_{\mathrm{I}}}<\mathrm{x}<\sqrt{\mu_{\mathrm{II}}},\\
    \frac{\coth{\left(\frac{\sqrt{\mu_{\mathrm{II}}}}{2l}\left(\sigma^{+}_{0}-\hat{\sigma}^{-}\right)\right)}}{\coth{\left(\frac{\sqrt{\mu_{\mathrm{I}}}}{2l}\left(\sigma^{+}_{0}-\sigma^{-}\right)\right)}}, &\mathrm{x}>\sqrt{\mu_{\mathrm{II}}},
    \end{dcases}\label{Jnt_6_sigma_hat_-}
\end{equation}
where $\hat{\sigma}^{\pm}$ denote Eddington–Finkelstein-like coordinates in region II of the spacetime. One can readily verify that Eqs.~(\ref{Jnt_5_F^-_skok}) and (\ref{Jnt_6_sigma_hat_-}) are mutually consistent. Moreover, Eq.~(\ref{Jnt_6_sigma_hat_-}) serves as the defining relation for the $\hat{\sigma}^{-}$ coordinate, while the other coordinate remains unchanged, $\hat{\sigma}^{+}=\sigma^{+}$. Therefore, we conclude that the solution in region II takes the form:
\begin{widetext}
\begin{equation}
    \begin{dcases}\mathrm{RI}\left(\mathrm{F}^{+}_{\mathrm{I}},\mathrm{F}^{-}_{\mathrm{I}}\left[1+\frac{\mu_{\mathrm{II}}-\mu_{\mathrm{I}}}{\mu_{\mathrm{I}}}\cosh^{2}{\left(\frac{\sqrt{\mu_{\mathrm{I}}}}{2l}\left(\sigma^{+}_{0}-\sigma^{-}\right)\right)}\right],\sqrt{\left(\mu_{\mathrm{I}}+1\right)^{2}+\frac{2Ml}{3k\pi^{2}}}-1\right),&\mathrm{x}<\sqrt{\mu_{\mathrm{I}}},\\
    \mathrm{RI}\left(\mathrm{F}^{+}_{\mathrm{I}},\mathrm{F}^{-}_{\mathrm{I}}\left[1-\frac{\mu_{\mathrm{II}}-\mu_{\mathrm{I}}}{\mu_{\mathrm{I}}}\sinh^{2}{\left(\frac{\sqrt{\mu_{\mathrm{I}}}}{2l}\left(\sigma^{+}_{0}-\sigma^{-}\right)\right)}\right],\sqrt{\left(\mu_{\mathrm{I}}+1\right)^{2}+\frac{2Ml}{3k\pi^{2}}}-1\right),&\mathrm{x}>\sqrt{\mu_{\mathrm{I}}}.
    \end{dcases}\label{part_2_sol_R}
\end{equation}
\end{widetext}

Eq.~(\ref{part_2_sol_R}) describes how the spacetime is modified when an infalling shockwave with mass $M$ is introduced. We choose $\mu_{\mathrm{I}}=0$ as the massless reference for the reduced Poincar\'e AdS$_2$ collapse. Then, the initial spacetime is described by $\mathrm{RI}(-1,1,0)$. Taking the limit $\mu\to0$ in the solution (\ref{RI}) one obtains:
\begin{equation}
    \mathrm{d}s^{2}=-\mathrm{x}^{2}\mathrm{d}t^{2}+\frac{l^{2}\mathrm{dx}^{2}}{\mathrm{x}^{2}},\hspace{2mm}\frac{1}{\mathrm{x}}=\frac{1}{2l}\left(\int\frac{\mathrm{d}x^{+}}{\mathrm{F}^{+}}+\int\frac{\mathrm{d}x^{-}}{\mathrm{F}^{-}}\right),\label{DR5DCS:mu_to_0_AdS}
\end{equation}
where we have used only the second chart, corresponding to $\mathrm{x}>\sqrt{\mu}$, and set $\mu=0$. One can readily verify that this metric indeed describes AdS spacetime in Poincar\'e coordinates. Under the coordinate transformation $\mathrm{x}=-1/\mathrm{z}$, the metric is immediately brought into the standard Poincar\'e patch form, namely
\begin{equation}
    \mathrm{d}s^{2}=\frac{-\mathrm{d}t^{2}+l^{2}\mathrm{d}\mathrm{z}^{2}}{\mathrm{z}^{2}},\hspace{2mm}\mathrm{z}=-\frac{1}{2l}\left(\int\frac{\mathrm{d}x^{+}}{\mathrm{F}^{+}}+\int\frac{\mathrm{d}x^{-}}{\mathrm{F}^{-}}\right).\label{AdS_z_deff}
\end{equation}
Taking the $\mu_{\mathrm{I}}\to0$ limit in (\ref{part_2_sol_R}) yields the following solution in region II of the spacetime:
\begin{equation}
    \mathrm{RI}\left(-1,1-\mu\left(\frac{\sigma^{+}_{0}-\sigma^{-}}{2l}\right)^{2},\sqrt{1+\frac{2Ml}{3k\pi^{2}}}-1\right).\label{part_2_sol_grav_collapse}
\end{equation}
The $\hat{\sigma}^{\pm}$ coordinates following the collapse are therefore:
\begin{align}
    \hat{\sigma}^{+}&=\sigma^{+},\label{class_colaps_hat_sigma^+}\\
    \hat{\sigma}^{-}&=\sigma^{+}_{0}-\frac{l}{\sqrt{\mu}}\ln{\left|\frac{1+\frac{\sqrt{\mu}}{2l}\left(\sigma^{+}_{0}-\sigma^{-}\right)}{1-\frac{\sqrt{\mu}}{2l}\left(\sigma^{+}_{0}-\sigma^{-}\right)}\right|}.\label{class_colaps_hat_sigma^-}
\end{align}
Then, the solution in region II of the spacetime is given by:
\begin{equation}
    \begin{aligned}
        \frac{1}{2\sqrt{\mu}}\ln\left|\frac{\mathrm{x}-\sqrt{\mu}}{\mathrm{x}+\sqrt{\mu}}\right|&=-\ln\delta+\frac{1}{2\sqrt{\mu}}\ln{\left|\frac{1+\hat{\mathrm{x}}\sqrt{\mu}}{1-\hat{\mathrm{x}}\sqrt{\mu}}\right|},\\
        \mathrm{F}^{+}\mathrm{F}^{-}e^{2\rho}&=-\mathrm{x}^{2}+\mu,
    \end{aligned}\label{DR5DCS:class_grav_collapse_sol}
\end{equation}
where we have used the collapse-adapted coordinates $(\delta,\hat{\mathrm{x}})$ defined by:
\begin{equation}
    \hat{\mathrm{x}}\equiv\frac{\sigma_{0}^{+}-\sigma^{-}}{2l},\hspace{5mm}\delta\equiv e^{-\frac{\sigma^{+}-\sigma^{+}_{0}}{2l}},\label{2D_dil_grav:x_hat_delta_coord}
\end{equation}
In the common $\sigma^\pm$ chart the coordinate transformations take the form:
\begin{equation}
    \mathrm{F}^{+}=-1\hspace{5mm}\land\hspace{5mm}\mathrm{F}^{-}=1-\mu\hat{\mathrm{x}}^{2}.\label{DR5DCS:class_collapse_coordinate_trans}
\end{equation}
Note that, on the shockwave hypersurface $\delta=1$, equations reduce to the solution (\ref{DR5DCS:mu_to_0_AdS}). The horizon and the singularity remain $\mathrm{x}_{\mathrm{H}}=\sqrt{\mu}$ and $\mathrm{x}_{\mathrm{S}}=0$, respectively, or in terms of the $\sigma^{\pm}$ coordinates:
\begin{equation}
    \hat{\mathrm{x}}_{\mathrm{H}}=-\frac{1}{\sqrt{\mu}},\hspace{5mm}\ln\delta_{\mathrm{S}/i^{0}}=\frac{1}{2\sqrt{\mu}}\ln{\left|\frac{1+\hat{\mathrm{x}}_{\mathrm{S}/i^{0}}\sqrt{\mu}}{1-\hat{\mathrm{x}}_{\mathrm{S}/i^{0}}\sqrt{\mu}}\right|}.\label{DR5DCS:horizont_singularnost_kolaps_class}
\end{equation}
Observe that these two hypersurfaces approach a common endpoint at $\sigma^{+}_{\mathrm{E}}=+\infty$. Another important point is that the two limits, $\mathrm{x}\to0$ (corresponding to the singularity) and $\mathrm{x}\to+\infty$ (corresponding to the timelike AdS conformal boundary labeled $i^{0}$), are described by the same formula in Eq.~(\ref{DR5DCS:horizont_singularnost_kolaps_class}). The logarithmic term admits two distinct branches. The singularity is characterized by the branch where $\hat{\mathrm{x}}_{\mathrm{S}}<-1/\sqrt{\mu}$, whereas the conformal boundary is associated with the interval $-1/\sqrt{\mu}<\hat{\mathrm{x}}_{\mathrm{B}}<0$.

\begin{figure}[htbp]
    \includegraphics[width=0.48\textwidth]{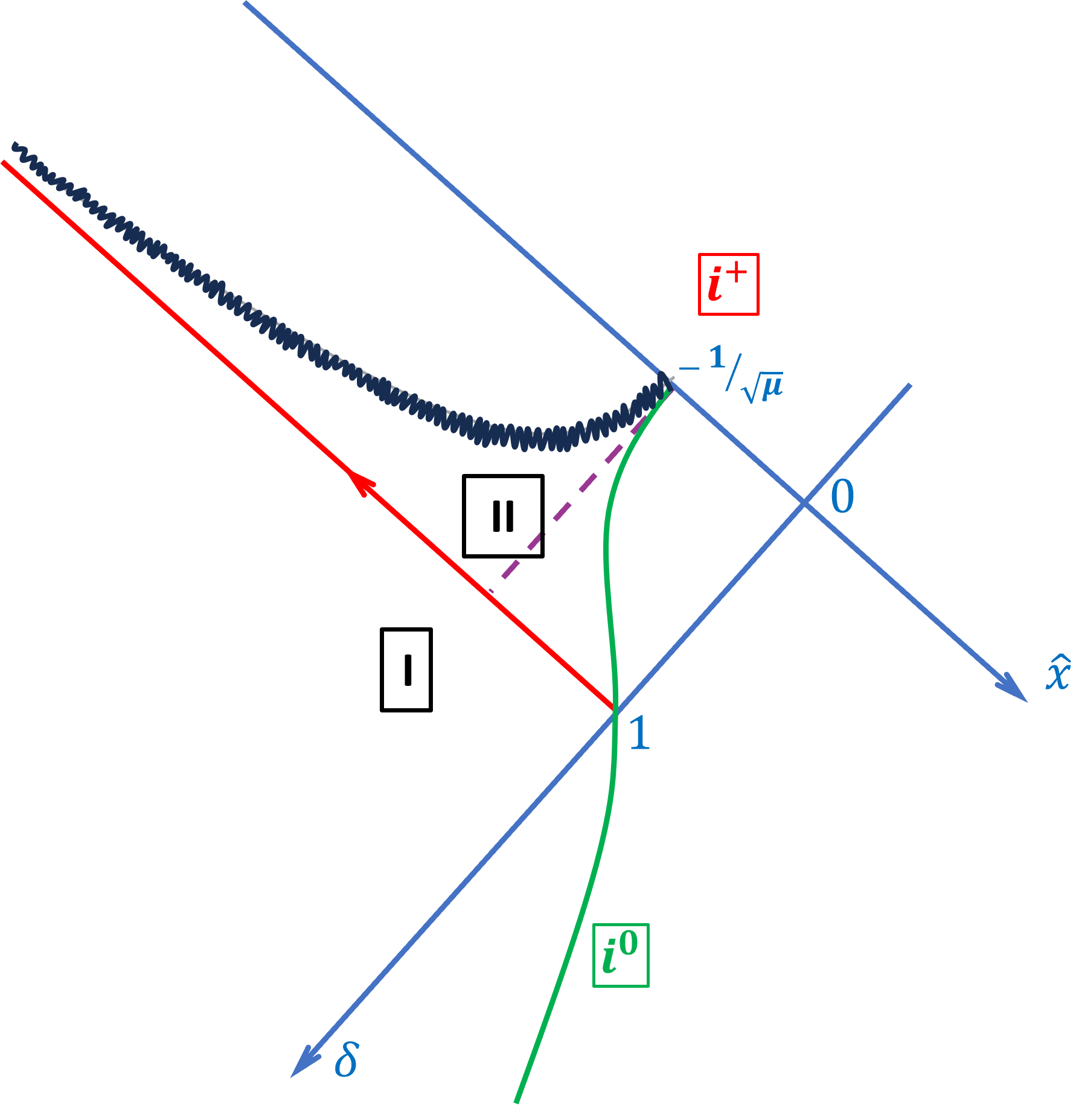}
    \caption{Classical gravitational collapse scenario for the BTZ black hole  in $(\delta,\hat{\mathrm{x}})$ coordinates is illustrated in this figure. The ingoing shockwave at $\delta=1$, shown in red, divides the spacetime into two distinct regions, labeled region I and region II. Through the relation $\mathrm{x}=-1/\mathrm{z}$, spatial infinity is identified with $\mathrm{z}=0$, while the spacetime boundary at $\mathrm{x}=0$ is mapped to $\mathrm{z}\to -\infty$. As a result, the ingoing shockwave intersects the spacetime boundary only at infinity, and it is exactly at this location that the singularity forms. In Fig.~\ref{fig:BTZ_diagram}, this singularity is shown as the wavy black line. The event horizon,  dashed purple line, links the singularity to spatial infinity at future time infinity $i^{+}$, which is located at coordinates $(0,-1/\sqrt{\mu})$. The explicit forms of these hypersurfaces are given in Eq.~(\ref{DR5DCS:horizont_singularnost_kolaps_class}), and the spacetime metric with the corresponding tortoise coordinate is given in Eq.~(\ref{DR5DCS:class_grav_collapse_sol}).}\label{fig:BTZ_diagram}
\end{figure}

Next, we turn to the analysis of solutions of type RII given in Eq.~\eqref{RII}. Since $\partial_{-}\mathrm{x}_{<}=\partial_{-}\mathrm{x}_{>}$, Eqs.~\eqref{Scalar_field_scalar_invariants} and \eqref{oo5} also require continuity of $\partial_{+}\mathrm{x}$ when both sides are RII. Equation~\eqref{Jnt_2} then gives $M=0$.

Finally, one needs to investigate what happens if the solution in one spacetime region is of type RI, while the solution in the other region is of type RII. For a static RII side, the common ingoing normalization and continuity of $\partial_-\mathrm{x}$ and $\rho$ give $\mathcal{D}=1$. On that interval, Eq.~\eqref{RII} gives the $\mu=-1$ AdS vacuum. By Eq.~\eqref{Jnt_4_mu_skok}, a positive-energy shockwave can connect this initial AdS geometry to a final RI black hole.

Observe that Eq.~(\ref{part_2_sol_grav_collapse}) implies the proper relation between the mass of a BTZ black hole and the parameter $\mu$ is:
\begin{equation}
    \mu=\sqrt{1+\frac{2Ml}{3k\pi^{2}}}-1.\label{DR5DCS:mu_mass_relation}
\end{equation}
Here $M$ is measured relative to the $\mu_{\mathrm{I}}=0$ reference. This outcome agrees with the result obtained in \cite{Crisostomo:2000bb}. It can likewise be reproduced using the five-dimensional ADM formalism \cite{Banados:1993ur}, or by employing the holographic framework together with the boundary stress-energy tensor \cite{Banados:2004zt}.

\subsubsection{Conformal diagram}\label{Sec:DR5DCS_class_collapse_conformal_diagram}

In this subsection, we construct the conformal diagram for the classical gravitational collapse scenario, illustrated in Fig.~\ref{fig:BTZ_diagram}. For reference, App.~\ref{Sec:DR5DCS:conf_diag_BTZ} describes in detail how to construct the conformal diagram of the static BTZ black hole. The resulting diagram appears in Fig.~\ref{fig:BTZ_eternal_diagram}. Region I represents the reduced $\mu=0$ geometry, whose metric and tortoise coordinate are given in Eq.~(\ref{DR5DCS:mu_to_0_AdS}). We have seen that, by performing the substitution $\mathrm{x}=-1/\mathrm{z}$, one obtains the Poincar\'e patch of the two-dimensional AdS spacetime, as defined in Eq.~(\ref{AdS_z_deff}). Because $\mathrm{x}>0$ implies $\mathrm{z}<0$, the spacetime of region I corresponds to a part of the left Poincar\'e patch. We now define the conformal coordinates as:
\begin{equation}
    \begin{aligned}
        \mathrm{x}^{+}&=\arctan\left(\frac{\sqrt{\mu}}{2l}\left(\sigma^{+}-\sigma^{+}_{0}\right)\right),\\
        \mathrm{x}^{-}&=\arctan\left(\frac{\sqrt{\mu}}{2l}\left(\sigma^{-}-\sigma^{+}_{0}\right)\right).
    \end{aligned}\label{BTZ:confromal_coord}
\end{equation}
Then, the timelike AdS conformal boundary, characterized by $\mathrm{x}\to\infty$ prior to the shockwave, corresponds to $\mathrm{z}=0$, or $\sigma^{+}=\sigma^{-}$. In terms of the conformal coordinates (\ref{BTZ:confromal_coord}), this condition becomes $\mathrm{x}^{+}=\mathrm{x}^{-}$. Conversely, the null edge of the reduced Poincar\'e patch at $\mathrm{x}=0$ corresponds to the limit $\mathrm{z}\to-\infty$. This edge is regular in the two-dimensional metric and singular in the five-dimensional lift. Its two null segments are
\begin{equation}
    \begin{aligned}
        \sigma^{+}\to-\infty\hspace{5mm}&\Longrightarrow\hspace{5mm}\mathrm{x}^{+}=-\frac{\pi}{2},\\
        \sigma^{-}\to\infty\hspace{5mm}&\Longrightarrow\hspace{5mm}\mathrm{x}^{-}=\frac{\pi}{2},
    \end{aligned}
\end{equation}
In the absence of the shockwave, we simply recover the left Poincar\'e patch of AdS spacetime. Once the infalling matter is introduced, the region I terminates at the shockwave hypersurface, which slices through the left Poincar\'e patch along $\sigma^{+}=\sigma^{+}_{0}$. In terms of the conformal coordinates, this corresponds to $\mathrm{x}^{+}=0$. Consequently, region II occupies the part of the spacetime characterized by $\mathrm{x}^{+}>0$.

In region II, the timelike AdS conformal boundary is again located at $\mathrm{z}=0$. Due to the change in the asymptotic coordinates, however, this hypersurface becomes curved. Its form is determined by Eq.~(\ref{DR5DCS:horizont_singularnost_kolaps_class}), which can be written as:
\begin{align}
    \hat{\mathrm{x}}_{i^{0}}\sqrt{\mu}=&\frac{\delta_{i^{0}}^{2\sqrt{\mu}}-1}{\delta_{i^{0}}^{2\sqrt{\mu}}+1}=\tanh(\sqrt{\mu}\ln\delta_{i^{0}})\nonumber\\
    &\Longrightarrow\hspace{2mm}\mathrm{x}^{-}_{i^{0}}=\arctan\bigg{(}\tanh\left(\tan\mathrm{x}^{+}_{i^{0}}\right)\bigg{)},\label{CD1}
\end{align}

in the conformal coordinates (\ref{BTZ:confromal_coord}). The other branch of Eq.~(\ref{DR5DCS:horizont_singularnost_kolaps_class}) defines the singularity hypersurface generated by the gravitational collapse. The singularity is given by:
\begin{align}
    \hat{\mathrm{x}}_{\mathrm{S}}\sqrt{\mu}=&\frac{\delta_{\mathrm{S}}^{2\sqrt{\mu}}+1}{\delta_{\mathrm{S}}^{2\sqrt{\mu}}-1}=\coth(\sqrt{\mu}\ln\delta_{\mathrm{S}})\nonumber\\
    &\Longrightarrow\hspace{2mm}\mathrm{x}_{\mathrm{S}}^{-}=\arctan\bigg{(}\coth\left(\tan\mathrm{x}^{+}_{\mathrm{S}}\right)\bigg{)},\label{CD2}
\end{align}
in the conformal coordinates (\ref{BTZ:confromal_coord}). Finally, the horizon becomes:
\begin{equation}
    \hat{\mathrm{x}}_{\mathrm{H}}\sqrt{\mu}=-1\hspace{5mm}\Longrightarrow\hspace{5mm}\mathrm{x}^{-}_{\mathrm{H}}=\frac{\pi}{4}.\label{CD3}
\end{equation}

\begin{figure}[!htbp]
    \centering
    \includegraphics[width=0.48\textwidth,height=0.75\textheight,keepaspectratio]{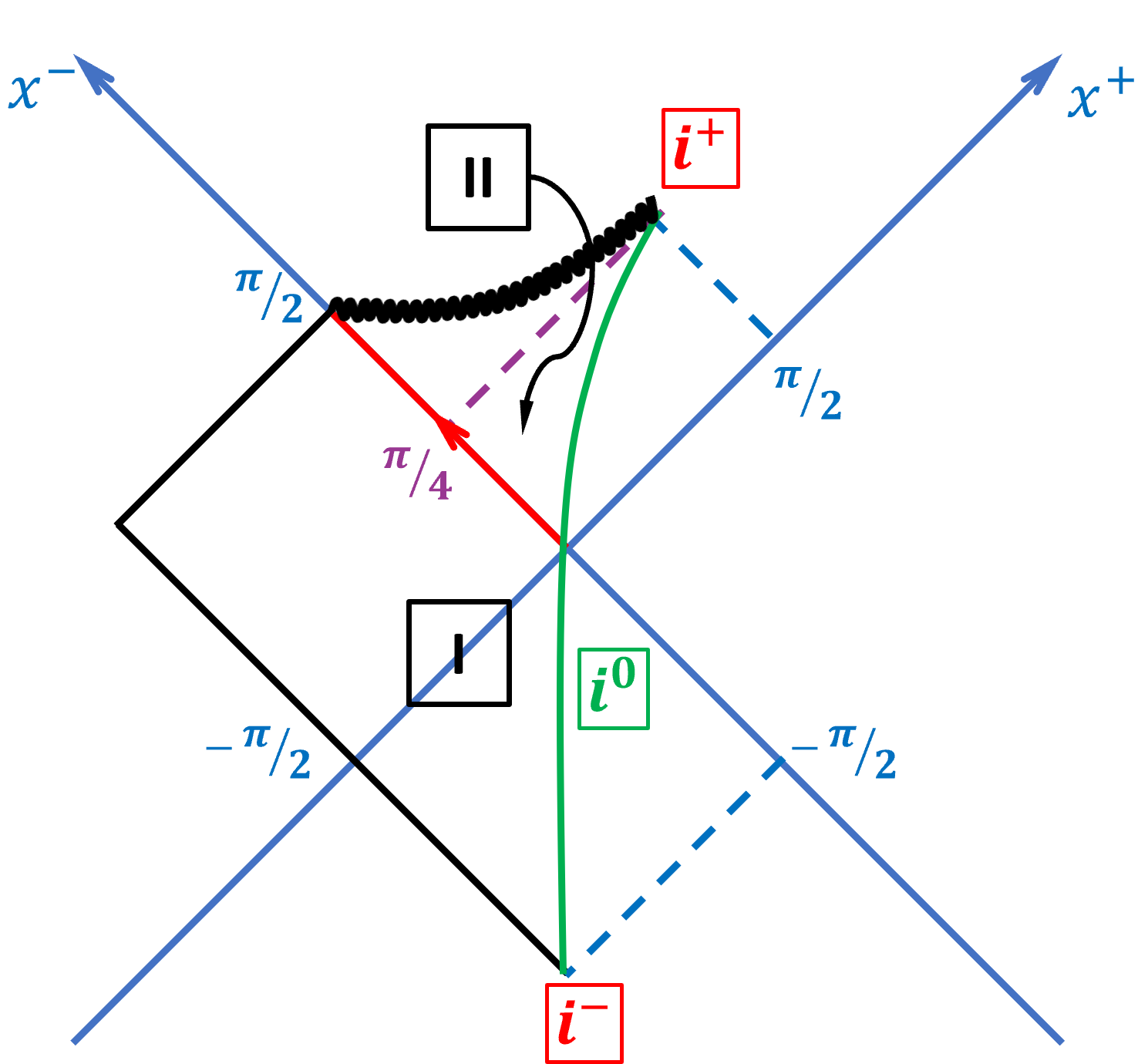}
    \caption{Penrose diagram of the classical gravitational collapse for the BTZ black hole is depicted in this figure. Both region I, prior to the collapse, and region II, following the collapse, are clearly displayed. Region I corresponds to the part of the left Poincar\'e patch of AdS spacetime discussed above. It is separated from the other region by the ingoing shockwave hypersurface, depicted in red. The spacetime boundary at $\mathrm{x}=0$ is shown as the black line within region I. It extends into region II, where it represents the black hole singularity (the wavy black line), which is concealed behind the event horizon (dashed purple line). The spatial infinity $i^{0}$ appears as a smooth green line which extends in both regions. The figure also displays both future and past time infinity $i^{\pm}$.}\label{fig:BTZ_conformal_diagram}
\end{figure}

The dashed line in Fig.~\ref{fig:BTZ_conformal_diagram} shows the region II segment of the event horizon. The ray $\mathrm{x}^{-}=\pi/4$ continues through the shockwave into region I up to $\mathrm{x}^{+}=-\pi/2$. These three hypersurfaces (\ref{CD1}), (\ref{CD2}), and (\ref{CD3}) approach the common endpoint at future time infinity $i^{+}$. The coordinates of the future time infinity point $i^{+}$ and the past time infinity point $i^{-}$ are:
\begin{equation}
    i^{+}=\left(\frac{\pi}{4},\frac{\pi}{2}\right),\hspace{5mm}i^{-}=\left(-\frac{\pi}{2},-\frac{\pi}{2}\right).
\end{equation}
respectively, in the format $(\mathrm{x}^{-},\mathrm{x}^{+})$. The conformal diagram is shown in Fig.~\ref{fig:BTZ_conformal_diagram}.

\section{Adding quantum corrections}\label{Sec:DR5DCS_q_corrs}

In this section, we incorporate quantum corrections into the classical DR5DCS action (\ref{5DCS_RIMANOVSKI}). These corrections are included via the Polyakov–Liouville action (\ref{SPL}), in the same manner as in the BPP \cite{BPPcolaps} and DREH \cite{DREH1,DREH2} models. As in the DREH model, equations cannot be solved exactly, so we adopt the perturbative method presented in \cite{DREH2}. Because the Polyakov--Liouville action is independent of the dilaton and no counterterms are added, the dilaton Equation of motion (\ref{EoM_delta_phi_no_torsion}) remains unchanged. In contrast, the metric equation of motion (\ref{EoM_delta_g_mu_nu_no_torsion}) is modified by the EMT of the quantum fields (\ref{tei}). We now directly express the metric equation in the conformal gauge (\ref{Konformni_gauge}):
\begin{align}
    &\bigg{(}\mathrm{x}^{2}+1-l^{2}(\nabla\mathrm{x})^{2}\bigg{)}\partial_{\pm}\left(e^{-2\rho}\partial_{\pm}\mathrm{x}\right)\nonumber\\
    &\hspace{1.5cm}=\varepsilon\bigg{[}\left(\partial_{\pm}\rho\right)^{2}-\partial^{2}_{\pm}\rho+t_{\pm}(x^{\pm})\bigg{]}e^{-2\rho},\label{DR5DCS_Eq1}\\
    &\bigg{(}\mathrm{x}^{2}+1-l^{2}(\nabla\mathrm{x})^{2}\bigg{)}\left(\frac{2\mathrm{x}}{l^{2}}-\Box\mathrm{x}\right)=-\frac{\varepsilon}{2}R,\label{DR5DCS_Eq2_trace}
\end{align}
where, in the second line, we have made use of the trace anomaly of the scalar-field EMT, namely $\langle\Delta T^{(f)}\rangle=\frac{\hbar}{24\pi}R$. Moreover, we introduce a natural perturbative parameter $\varepsilon=\frac{\hbar}{72k\pi^{3}}$. We then evaluate the quantum-corrected solution corresponding to the first branch (\ref{RI}). The derivatives of the dilaton field and of the metric take the form:
\begin{equation}
    \partial_{\pm}\mathrm{x}=-\frac{\mathrm{x}^{2}-\mu}{2l\mathrm{F}^{\pm}},\hspace{2mm}\partial_{\pm}\rho=-\frac{\mathrm{x}}{2l\mathrm{F}^{\pm}}-\frac{1}{2}\partial_{\pm}\ln\bigl|\mathrm{F}^{\pm}{\bigr|}.\label{Izvodi_DR5DCS}
\end{equation}

The first step in the perturbative treatment of these equations is to expand the fields to first order in $\varepsilon$, i.e. $\mathrm{x}\mapsto\mathrm{x}+\varepsilon\theta$ and $\rho\mapsto\rho+\varepsilon\alpha$. Since both $\partial_{\pm}\!\left(e^{-2\rho}\partial_{\pm}\mathrm{x}\right)$ and $\frac{2\mathrm{x}}{l^{2}}-\Box\mathrm{x}$ are already of first order in $\varepsilon$, quantity $\mathrm{x}^{2}+1-l^{2}(\nabla\mathrm{x})^{2}$ is evaluated at zeroth order. The same reasoning applies to the EMT components. A straightforward calculation based on Eq.~(\ref{Izvodi_DR5DCS}) gives:
\begin{equation}
    \begin{aligned}
        &\mathrm{x}^{2}+1-l^{2}(\nabla\mathrm{x})^{2}=\mu+1,\hspace{3mm}R=-\frac{2}{l^{2}},\\
        &\left(\partial_{\pm}\rho\right)^{2}-\partial^{2}_{\pm}\rho+t_{\pm}(x^{\pm})=\frac{t_{\pm}(\sigma^{\pm})}{\mathrm{F}^{\pm2}}+\frac{\mu}{4l^{2}\mathrm{F}^{\pm2}}.
    \end{aligned}\label{123}
\end{equation}
Upon substituting Eq.~(\ref{123}), the equations of motion (\ref{DR5DCS_Eq1}) and (\ref{DR5DCS_Eq2_trace}) take the form:
\begin{align}
    &\partial_{\pm}\left(e^{-2\rho}\partial_{\pm}\theta-\frac{\alpha}{l}\mathrm{F}^{\mp}\right)=\frac{e^{-2\rho}}{\mu+1}\left[\frac{t_{\pm}(\sigma^{\pm})}{\mathrm{F}^{\pm2}}+\frac{\mu}{4l^{2}\mathrm{F}^{\pm2}}\right],\label{QR1}\\
    &2\theta+4l^{2}e^{-2\rho}\partial_{+}\partial_{-}\theta+4\mathrm{x\alpha}=\frac{1}{\mu+1}.\label{QR2}
\end{align}
The next step is to integrate Eq.~(\ref{QR1}) and derive the closed-form expressions for the derivatives of $\theta$. These expressions are given by:
\begin{align}
    \partial_{\pm}\theta=\frac{1}{2l}\mathrm{F}^{\mp}&\left[\mathcal{D}_{1}+2\alpha+\frac{\mathrm{G}^{\mp}}{\mathrm{F}^{\mp}}\right]e^{2\rho}\nonumber\\
    &-\frac{1}{\mu+1}\mathrm{F}^{\mp}e^{2\rho}\int\frac{\mathrm{d}x^{\pm}}{\mathrm{F}^{\pm}}\frac{t_{\pm}(\sigma^{\pm})}{\mathrm{x}^{2}-\mu},\label{QR3}
\end{align}
where the function $\mathcal{D}_{1}$ is defined through:
\begin{equation}
    \frac{\mathrm{d}\mathcal{D}_{1}}{\mathrm{dx}}=\frac{1}{\mu+1}\frac{\mu}{\left(\mathrm{x}^{2}-\mu\right)^{2}}.\label{D_deff_DR5DCS}
\end{equation}

Next, we need to remove the function $\alpha$ from Eq.~(\ref{QR3}). This can be achieved by employing Eq.~(\ref{QR2}). As a result, we obtain two first-order differential equations for $\theta$: one involving $\partial_{+}\theta$ and the other involving $\partial_{-}\theta$. These equations can be solved, leading to:
\begin{widetext}
\begin{equation}
    \begin{aligned}
        \mathrm{x}\theta=\;\mathrm{H}^{\mp}+\frac{1}{2}\left(\mathrm{x}^{2}-\mu\right)&\left[\frac{\mathrm{G}^{-}}{\mathrm{F}^{-}}+\frac{\mathrm{G}^{+}}{\mathrm{F}^{+}}+2\alpha+\mathcal{D}_{1}\right]+\frac{\mathrm{x}}{2(\mu+1)}+\int\mathrm{dx}\mathcal{D}_{1}\mathrm{x}\\
        &+\frac{1}{\mu+1}\int\frac{\mathrm{d}x^{\pm}}{\mathrm{F}^{\pm}}\mathrm{x}\left(\mathrm{x}^{2}-\mu\right)\int\frac{\mathrm{d}x^{\pm}}{\mathrm{F}^{\pm}}\frac{t_{\pm}(\sigma^{\pm})}{\mathrm{x}^{2}-\mu}-l\frac{\mathrm{x}^{2}-\mu}{\mu+1}\int\frac{\mathrm{d}x^{\mp}}{\mathrm{F}^{\mp}}\frac{t_{\mp}(\sigma^{\mp})}{\mathrm{x}^{2}-\mu},\label{QR4}
    \end{aligned}
\end{equation}
\end{widetext}
where $\mathrm{H}^{\mp}$ represent another set of arbitrary functions. Furthermore, by using Eq.~(\ref{QR3}) we have removed the remaining derivative term $\partial_{\mp}\theta$, which reintroduces the function $\alpha$. Requiring that the two equations in Eq.~(\ref{QR4}) coincide then imposes the following consistency condition on the functions $\mathrm{H}^{\mp}$:
\begin{align}
    \mathrm{H}^{-}-\frac{l}{\mu+1}&\int\frac{\mathrm{d}x^{-}}{\mathrm{F}^{-}}t_{-}(\sigma^{-})\nonumber\\
    &=\mathrm{H}^{+}-\frac{l}{\mu+1}\int\frac{\mathrm{d}x^{+}}{\mathrm{F}^{+}}t_{+}(\sigma^{+})=C,
\end{align}
where we have included an integration constant $C$. It may be interpreted as the integration constant of $\int\mathrm{dx}\mathcal{D}_{1}\mathrm{x}$. Consequently, by eliminating the $\mathrm{H}^{\mp}$ functions, we obtain:
\begin{align}
    \mathrm{x}\theta=\frac{1}{2}\left(\mathrm{x}^{2}-\mu\right)&\left[\frac{\mathrm{G}^{-}}{\mathrm{F}^{-}}+\frac{\mathrm{G}^{+}}{\mathrm{F}^{+}}+2\alpha+\mathcal{D}_{1}\right]\nonumber\\
    &\hspace{-5mm}+\frac{\mathrm{x}}{2(\mu+1)}+\int\mathrm{dx}\mathcal{D}_{1}\mathrm{x}+\frac{\mathrm{I}'_{+}+\mathrm{I}'_{-}}{2(\mu+1)},\label{QR5}
\end{align}
where the integrals $\mathrm{I}_{\pm}'$ are defined as follows:
\begin{equation}
    \mathrm{I}_{\pm}'=2\int\frac{\mathrm{d}x^{\pm}}{\mathrm{F}^{\pm}}\mathrm{x}\left(\mathrm{x}^{2}-\mu\right)\int\frac{\mathrm{d}x^{\pm}}{\mathrm{F}^{\pm}}\frac{t_{\pm}(\sigma^{\pm})}{\mathrm{x}^{2}-\mu}.\label{I'_deff_DR5DCS}
\end{equation}

By following the method outlined in \cite{DREH2}, a final integration remains to be carried out. Isolating $\alpha$ from Eq.~(\ref{QR3}) and substituting it into Eq.~(\ref{QR5}) transforms Eq.~(\ref{QR5}) into a first-order differential equation for $\theta$. As before, there are two such equations, depending on whether the derivative $\partial_{\pm}\theta$ appears. Solving these equations introduces two additional arbitrary functions, which are then determined by imposing mutual consistency of the two solutions. In this way, one ultimately obtains the following expression for the final solution of $\theta$:
\begin{align}
    &\frac{\theta}{\mathrm{x}^{2}-\mu}=\frac{1}{2l}\left(\int\mathrm{d}x^{+}\frac{\mathrm{G}^{+}}{\mathrm{F}^{+2}}+\int\mathrm{d}x^{-}\frac{\mathrm{G}^{-}}{\mathrm{F}^{-2}}\right)\nonumber\\
    &\hspace{1mm}-\int\frac{\mathrm{dx}}{\left(\mathrm{x}^{2}-\mu\right)^{2}}\left[\frac{\mathrm{x}}{\mu+1}+2\int\mathrm{dx}\mathcal{D}_{1}\mathrm{x}\right]+\frac{\mathrm{I}_{+}+\mathrm{I}_{-}}{\mu+1},\label{QR6}
\end{align}
 where we have introduced another set of integrals:
 \begin{equation}
     \mathrm{I}_{\pm}=\int\frac{\mathrm{d}x^{\pm}}{\mathrm{F}^{\pm}}\frac{1}{\mathrm{x}^{2}-\mu}\int\frac{\mathrm{d}x^{\pm}}{\mathrm{F}^{\pm}}t_{\pm}(\sigma^{\pm}).\label{I_deff_DR5DCS}
 \end{equation}
\begin{widetext}
The final step consists in reverting to the quantum-corrected quantities. We begin by examining the quantum-corrected metric:
\begin{align}
    \mathrm{F}^{+}\mathrm{F}^{-}e^{2\rho}&=-(\mathrm{x}^{2}-\mu)\left[1+\varepsilon\left(\frac{\mathrm{G}^{-}}{\mathrm{F}^{-}}+\frac{\mathrm{G}^{+}}{\mathrm{F}^{+}}+2\alpha\right)\right]\nonumber\\
    &=-\left(\mathrm{x}+\varepsilon\theta\right)^{2}+\mu+\varepsilon\left[\frac{\mathrm{x}}{\mu+1}+2\int\mathrm{dx}\mathcal{D}_{1}\mathrm{x}+\left(\mathrm{x}^{2}-\mu\right)\mathcal{D}_{1}\right]+\frac{\varepsilon}{\mu+1}\left(\mathrm{I}_{+}'+\mathrm{I}'_{-}\right),\label{QR7}
\end{align}
where Eq.~(\ref{QR5}) has been applied. We now determine the quantum-corrected tortoise coordinate by making use of Eq.~(\ref{QR6}): 
\begin{align}
    \frac{1}{2\sqrt{\mu}}\ln\left|\frac{\mathrm{x}-\sqrt{\mu}}{\mathrm{x}+\sqrt{\mu}}\right|+\frac{\varepsilon\theta}{\mathrm{x}^{2}-\mu}&+\varepsilon\int\frac{\mathrm{dx}}{\left(\mathrm{x}^{2}-\mu\right)^{2}}\left[\frac{\mathrm{x}}{\mu+1}+2\int\mathrm{dx}\mathcal{D}_{1}\mathrm{x}\right]-\frac{\varepsilon}{\mu+1}\left(\mathrm{I}_{+}+\mathrm{I}_{-}\right)\nonumber\\
    &=-\frac{1}{2l}\left[\int\frac{\mathrm{d}x^{+}}{\mathrm{F}^{+}}\left(1-\varepsilon\frac{\mathrm{G}^{+}}{\mathrm{F}^{+}}\right)+\int\frac{\mathrm{d}x^{-}}{\mathrm{F}^{-}}\left(1-\varepsilon\frac{\mathrm{G}^{-}}{\mathrm{F}^{-}}\right)\right].\label{QR8}
\end{align}
From this equation, it is evident that $\mathrm{G}^{\pm}$ indeed encode the quantum corrections to the coordinate transformations. The only remaining task is to explicitly evaluate all integrals over $\mathrm{x}$ that appear in Eqs.~(\ref{QR7}) and (\ref{QR8}). The integrals are given by:
\begin{align}
    \mathcal{D}_{1}&=-\frac{1}{2(\mu+1)}\left[\frac{1}{2\sqrt{\mu}}\ln\left|\frac{\mathrm{x}-\sqrt{\mu}}{\mathrm{x}+\sqrt{\mu}}\right|+\frac{\mathrm{x}}{\mathrm{x}^{2}-\mu}\right],\label{D_sol_DR5DCS}\\
    \frac{\mathrm{x}}{\mu+1}+2\int\mathrm{dx}\mathcal{D}_{1}\mathrm{x}+\left(\mathrm{x}^{2}-\mu\right)\mathcal{D}_{1}&=-\frac{\mathrm{x}^{2}}{\mu+1}\frac{1}{2\sqrt{\mu}}\ln\left|\frac{\mathrm{x}-\sqrt{\mu}}{\mathrm{x}+\sqrt{\mu}}\right|+C,\label{D_int_sol_DR5DCS}\\
    \int\frac{\mathrm{dx}}{\left(\mathrm{x}^{2}-\mu\right)^{2}}\left[\frac{\mathrm{x}}{\mu+1}+2\int\mathrm{dx}\mathcal{D}_{1}\mathrm{x}\right]&=\frac{1}{\mu+1}\frac{1}{4\sqrt{\mu}}\frac{\mathrm{x}}{\mathrm{x}^{2}-\mu}\ln\left|\frac{\mathrm{x}-\sqrt{\mu}}{\mathrm{x}+\sqrt{\mu}}\right|+C\frac{\mu+1}{\mu}\mathcal{D}_{1}.\label{D_int_int_sol_DR5DCS}
\end{align}
Finally, as anticipated, the integration constant $C$ is understood as the quantum correction to the constant $\mu$. In other words, we make the replacement $\mu+\varepsilon C\mapsto\mu$. This removes $C$ from both of the final Eqs.~(\ref{QR7}) and (\ref{QR8}). Consequently, the general quantum-corrected solution takes the form:
\begin{align}
    \mathrm{F}^{+}\mathrm{F}^{-}e^{2\rho}&=-\mathrm{x}^{2}+\mu-\frac{\varepsilon}{\mu+1}\left[\frac{\mathrm{x}^{2}}{2\sqrt{\mu}}\ln\left|\frac{\mathrm{x}-\sqrt{\mu}}{\mathrm{x}+\sqrt{\mu}}\right|-\mathrm{I}'\right],\label{DR5DCS:metric_sol}\\
    \frac{1}{2\sqrt{\mu}}\ln\left|\frac{\mathrm{x}-\sqrt{\mu}}{\mathrm{x}+\sqrt{\mu}}\right|&+\frac{\varepsilon}{\mu+1}\left[\frac{\mathrm{x}}{\mathrm{x}^{2}-\mu}\frac{1}{4\sqrt{\mu}}\ln\left|\frac{\mathrm{x}-\sqrt{\mu}}{\mathrm{x}+\sqrt{\mu}}\right|-\mathrm{I}\right]=-\frac{1}{2l}\left(\int\frac{\mathrm{d}x^{+}}{\mathrm{F}^{+}}+\int\frac{\mathrm{d}x^{-}}{\mathrm{F}^{-}}\right).\label{DR5DCS:tortoise_coord_sol}
\end{align}
\end{widetext}

We therefore find that the general quantum-corrected branch-one solution, which is continuously connected to the dimensionally reduced BTZ black hole at the classical level, is defined by $(\mathrm{F}^{+},\mathrm{F}^{-},\mu,t_{+}(\sigma^{+}),t_{-}(\sigma^{-}))$. The integrals (\ref{I'_deff_DR5DCS}) and (\ref{I_deff_DR5DCS}) can be evaluated once the quantum state is chosen, because they depend on the functions $t_{\pm}(\sigma^{\pm})$. In particular, the quantum state $|0,x\rangle$ is characterized by $t_{\pm}(x^{\pm})=0$ (see App.~\ref{App:PL}). We have adopted the shorthand notation $\mathrm{I}=\mathrm{I}_{+}+\mathrm{I}_{-}$ and $\mathrm{I}'=\mathrm{I}_{+}'+\mathrm{I}_{-}'$. Note that these two integrals are not independent; they are related through the equations of motion, so once the quantum state is fixed, only one of them actually needs to be computed. A key property of the solution (\ref{DR5DCS:metric_sol}-\ref{DR5DCS:tortoise_coord_sol}) is that, in contrast to the DREH model \cite{DREH2}, Eq.~(\ref{DR5DCS:tortoise_coord_sol}) is not transcendental, and thus $\mathrm{x}$ can be written in terms of the coordinates using elementary functions.

Note that we have not addressed the dilaton equation of motion (\ref{EoM_delta_phi_no_torsion}) explicitly. This equation is automatically fulfilled once the solution (\ref{DR5DCS:metric_sol}-\ref{DR5DCS:tortoise_coord_sol}) is substituted, because it is equivalent to the metric equation combined with the EMT conservation law, which is obeyed by the quantum-corrected EMT (\ref{TEIpolja}). 

For completeness one could also consider the quantum-corrected branch-two solution. Yet this solution is not continuously connected to a well-behaved BTZ black hole and involves an arbitrary function, which likely originates from unfixed five-dimensional gauge transformations. Consequently, it does not constitute a physically meaningful solution. Therefore, we will not examine it further here.

\subsection{General static quantum-corrected solution}

In this subsection, we employ the static ansatz to the quantum-corrected equations of motion (\ref{pmpm_j_na_no_torsion}-\ref{trag_j_na_no_torsion}). Upon substituting the explicit expressions for the components of the EMT describing the quantum corrections (\ref{tei}), the metric equation of motion simplifies to:
\begin{widetext}
\begin{align}
    &t_{+}(\sigma^{+})=t_{-}(\sigma^{-})=\frac{1}{4l^{2}}\Xi,\label{HW0}\\
    &\frac{\Lambda}{2}\frac{\mathrm{d}}{\mathrm{dx}}\bigg{(}\mathrm{x}^{2}+1+\Lambda\mathcal{D}^{2}\bigg{)}^{2}=\varepsilon\left[\Xi+\frac{1}{4}\left(\mathcal{D}\frac{\mathrm{d}\Lambda}{\mathrm{dx}}\right)^{2}-\Lambda\mathcal{D}\frac{\mathrm{d}}{\mathrm{dx}}\left(\mathcal{D}\frac{\mathrm{d}\Lambda}{\mathrm{dx}}\right)\right],\label{HW1}\\
    &\Lambda\bigg{(}\mathrm{x}^{2}+1+\Lambda\mathcal{D}^{2}\bigg{)}\left(\mathcal{D}^{2}\frac{\de\Lambda}{\mathrm{dx}}+2\mathrm{x}\right)=-\varepsilon\left[\Xi+\frac{1}{4}\left(\mathcal{D}\frac{\mathrm{d}\Lambda}{\mathrm{dx}}\right)^{2}\right],\label{HW2}
\end{align}
where $\Xi$ is a constant related to the state of the quantum fields. To complete this system, we must also include the dilaton equation of motion (\ref{phi_j_na_no_torsion}). Since both the left-hand side and the right-hand side are of order $\varepsilon$, we can directly insert the classical static solution (\ref{RI}). The system of Eqs.~(\ref{HW1}) and (\ref{HW2}) then takes the form:
\begin{align}
    \frac{\mathrm{d\left(\Lambda\mathcal{D}^{2}\right)}}{\mathrm{dx}}&=-2\mathrm{x}-\frac{\varepsilon}{\mu+1}\left(\frac{\Xi+\mu}{\mathrm{x}^{2}-\mu}-1\right),\label{HW3}\\
    \mathcal{D}^{2}\frac{\mathrm{d}\Lambda}{\mathrm{dx}}&=-2\mathrm{x}+\frac{\varepsilon}{\mu+1}\left(\frac{\Xi+\mu}{\mathrm{x}^{2}-\mu}+1\right).\label{HW4}
\end{align}
Subtracting Eq.~(\ref{HW4}) from Eq.~(\ref{HW3}) gives the following solution for the function $\mathcal{D}$:
\begin{equation}
    \frac{\mathrm{d}\mathcal{D}^{2}}{\mathrm{dx}}=\frac{2\varepsilon}{\mu+1}\frac{\Xi+\mu}{(\mathrm{x}^{2}-\mu)^{2}}=2\varepsilon\left(\frac{\Xi}{\mu}+1\right)\frac{\mathrm{d}\mathcal{D}_{1}}{\mathrm{dx}}\hspace{5mm}\Longrightarrow\hspace{5mm}\mathcal{D}^{2}=1+2\varepsilon\left(\frac{\Xi}{\mu}+1\right)\mathcal{D}_{1},\label{HW5}
\end{equation}
where we have employed Eq.~(\ref{D_deff_DR5DCS}) to rewrite the solution for $\mathcal{D}$ in terms of the function $\mathcal{D}_{1}$, presented in Eq.~(\ref{D_sol_DR5DCS}). We normalize the static time by requiring $\mathcal{D}\to1$ at infinity. Upon substituting this expression for $\mathcal{D}$ into Eq.~(\ref{HW4}) and performing the integration, the metric function $\Lambda$ takes the form:
\begin{equation}
    \Lambda=-\mathrm{x}^{2}+\mu+\varepsilon\left(\frac{\Xi}{\mu}+1\right)\left[ \frac{\mathrm{x}}{\mu+1}+2\int\mathrm{dx}\mathcal{D}_{1}\mathrm{x}+\left(\mathrm{x}^{2}-\mu\right)\mathcal{D}_{1}\right]-\frac{\varepsilon}{\mu+1}\frac{\Xi}{\mu}\left(\mathrm{x}-\sqrt{\mu}\right).\label{HW6}
\end{equation}
Finally, we determine the tortoise coordinate using Eq.~(\ref{tortuozna_koord}), which gives:
\begin{equation}
    \begin{aligned}
        \frac{\sigma}{l}=\frac{1}{2\sqrt{\mu}}\ln\left|\frac{\mathrm{x}-\sqrt{\mu}}{\mathrm{x}+\sqrt{\mu}}\right|&+\varepsilon\left(\frac{\Xi}{\mu}+1\right)\int\frac{\mathrm{dx}}{\left(\mathrm{x}^{2}-\mu\right)^{2}}\left[\frac{\mathrm{x}}{\mu+1}+2\int\mathrm{dx}\mathcal{D}_{1}\mathrm{x}\right]-\frac{\varepsilon\Xi}{4\mu^2(\mu+1)}\left(\ln\left|\frac{\mathrm{x}-\sqrt{\mu}}{\mathrm{x}+\sqrt{\mu}}\right|-\frac{\mathrm{x}-\sqrt{\mu}}{\mathrm{x}+\sqrt{\mu}}\right).
    \end{aligned}\label{HW7}
\end{equation}
The solutions (\ref{HW5}), (\ref{HW6}), and (\ref{HW7}) are expressed through the integrals (\ref{D_deff_DR5DCS}-\ref{D_int_int_sol_DR5DCS}). By substituting these expressions, we obtain the following final solution:
\begin{equation}
    \begin{aligned}
        \mathcal{D}&=1-\frac{\varepsilon}{2(\mu+1)}\left(\frac{\Xi}{\mu}+1\right)\left[\frac{1}{2\sqrt{\mu}}\ln\left|\frac{\mathrm{x}-\sqrt{\mu}}{\mathrm{x}+\sqrt{\mu}}\right|+\frac{\mathrm{x}}{\mathrm{x}^{2}-\mu}\right],\\
        \Lambda&=-\mathrm{x}^{2}+\mu-\frac{\varepsilon}{\mu+1}\left(\frac{\Xi}{\mu}+1\right)\frac{\mathrm{x}^{2}}{2\sqrt{\mu}}\ln\left|\frac{\mathrm{x}-\sqrt{\mu}}{\mathrm{x}+\sqrt{\mu}}\right|-\frac{\varepsilon}{\mu+1}\frac{\Xi}{\mu}\left(\mathrm{x}-\sqrt{\mu}\right),\\
        \frac{\sigma}{l}&=\frac{1}{2\sqrt{\mu}}\ln\left|\frac{\mathrm{x}-\sqrt{\mu}}{\mathrm{x}+\sqrt{\mu}}\right|+\frac{\varepsilon}{\mu+1}\left(\frac{\Xi}{\mu}+1\right)\frac{\mathrm{x}}{\mathrm{x}^{2}-\mu}\frac{1}{4\sqrt{\mu}}\ln\left|\frac{\mathrm{x}-\sqrt{\mu}}{\mathrm{x}+\sqrt{\mu}}\right|-\frac{\varepsilon\Xi}{4\mu^2(\mu+1)}\left(\ln\left|\frac{\mathrm{x}-\sqrt{\mu}}{\mathrm{x}+\sqrt{\mu}}\right|-\frac{\mathrm{x}-\sqrt{\mu}}{\mathrm{x}+\sqrt{\mu}}\right).
    \end{aligned}\label{DR5DCS:general_static_q_corr_sol}
\end{equation}
\end{widetext}
\subsection{Solution without energy flux at the asymptotic infinity}\label{Sec:DR5DCS:q_corr_Minkovski}

In this section, we derive the quantum-corrected AdS vacuum solution. Eq.~\eqref{HW0} gives zero net radial energy flux for every static state in this family. The Boulware state is selected by choosing $t_{\pm}(\sigma^{\pm})=0$. Equivalently, this means that the normal-ordered expectation value of the null EMT components vanishes with respect to the Eddington–Finkelstein coordinates (see App.~\ref{App:PL}). The general static solution (\ref{DR5DCS:general_static_q_corr_sol}) depends on the constant $\Xi$, which is fixed by the choice of vacuum through Eq.~(\ref{HW0}). Setting $\Xi=0$ selects the Boulware state, leading to:
\begin{equation}
    \begin{aligned}
        \mathcal{D}&=1-\frac{\varepsilon}{2(\mu+1)}\left[\frac{1}{2\sqrt{\mu}}\ln\left|\frac{\mathrm{x}-\sqrt{\mu}}{\mathrm{x}+\sqrt{\mu}}\right|+\frac{\mathrm{x}}{\mathrm{x}^{2}-\mu}\right],\\
        \Lambda&=-\mathrm{x}^{2}+\mu-\frac{\varepsilon}{\mu+1}\frac{\mathrm{x}^{2}}{2\sqrt{\mu}}\ln\left|\frac{\mathrm{x}-\sqrt{\mu}}{\mathrm{x}+\sqrt{\mu}}\right|,\\
        \frac{\sigma}{l}&=\frac{1}{2\sqrt{\mu}}\left[1+\frac{\varepsilon}{2(\mu+1)}\frac{\mathrm{x}}{\mathrm{x}^{2}-\mu}\right]\ln\left|\frac{\mathrm{x}-\sqrt{\mu}}{\mathrm{x}+\sqrt{\mu}}\right|.
    \end{aligned}\label{DR5DCS:general_AdS_vacuum_sol}
\end{equation}

This solution can be obtained directly from the general solution of the quantum-corrected equations of motion (\ref{DR5DCS:metric_sol}-\ref{DR5DCS:tortoise_coord_sol}). It is specified by $(\mathrm{F}^{+},\mathrm{F}^{-},\mu,0,0)$, which corresponds to the vanishing integrals \eqref{I'_deff_DR5DCS} and \eqref{I_deff_DR5DCS}. Once these integrals are set to zero, the two solutions coincide.

The important feature of the fluxless solution in the DREH model is that, in the limit of vanishing mass, it remains smoothly connected to the Minkowski vacuum solution \cite{DREH2}. This feature does not hold in the BPP model. As demonstrated in \cite{BPPcolaps}, the linear dilaton vacuum in the BPP framework has nonzero null stress components at both past and future null infinity. The $\mu\to0$ limit of Eq.~\eqref{DR5DCS:general_AdS_vacuum_sol} has vanishing null stress components at this order and retains the trace anomaly. In this limit the configuration approaches the quantum-corrected AdS spacetime, given by:
\begin{equation}
    \mathcal{D}=1,\hspace{2mm}\Lambda=-\mathrm{x}^{2}+\varepsilon\mathrm{x}+\varepsilon C,\hspace{2mm}\frac{\sigma}{l}=-\frac{1}{\mathrm{x}}-\frac{\varepsilon}{2\mathrm{x}^{2}}-\frac{\varepsilon C}{3\mathrm{x}^{3}},\label{DR5DCS:q_corr_AdS_vacuum}
\end{equation}
where we have retained the quantum correction $C$ to the $\mu$ constant. The two-dimensional metric remains locally AdS$_2$ through first order. The metric–dilaton pair differs from the classical vacuum even for $C=0$.

Trying to find the horizon reduces to demanding that the norm of the Killing vector vanishes, i.e. $\Lambda=0$. A regular first-order shift would have the form $\mathrm{x}_{\mathrm{H}}=\sqrt{\mu}+\mathcal{O}(\varepsilon)$. The expansion breaks down because the quantum correction to $\Lambda$ diverges when evaluated on the classical horizon. This breakdown suggests that quantum corrections remove the classical horizon in the Boulware state. The same behavior is observed in the DREH model \cite{DREH2}.

Another question that needs to be addressed is whether the solution (\ref{DR5DCS:general_AdS_vacuum_sol}) develops any singularities. In both the BPP and DREH models, the scalar curvature diverges on a certain hypersurface, which must therefore be identified as the boundary of the spacetime. A straightforward calculation of the scalar curvature reveals that it does not receive any quantum corrections within the first order in $\varepsilon$, i.e.:
\begin{equation}
    R=-\frac{2}{l^{2}}.
\end{equation}
From this analysis, we infer that no curvature singularities arise at first order in perturbation theory, and the solution represents a patch of the AdS$_{2}$. Nonetheless, one must keep in mind that $\mathrm{x}>0$, so within the DR5DCS framework, we must impose reflective boundary conditions on the hypersurface defined by $\mathrm{x}=0$. 

\subsection{Eternal black hole scenario}\label{Sec:DR5DCS:eternal_bh}

In this section, we present the eternal black hole scenario. It describes a black hole in equilibrium with its environment. Consequently, it corresponds to a static configuration and must be specified by choosing a particular value of the constant $\Xi$ within the general static solution (\ref{DR5DCS:general_static_q_corr_sol}). Because this is a black hole solution, it must possess a well-defined event horizon \cite{Kerol}. The event horizon is specified by the condition $\Lambda=0$, so the classical location of the horizon is $\mathrm{x}_{\mathrm{H}}=\sqrt{\mu}$. As long as the solution contains a term of the form $\ln|\mathrm{x}-\sqrt{\mu}|$, the quantum correction diverges at the classical horizon, just as in the fluxless solution discussed in the previous section. There is a unique value of $\Xi$ that eliminates the logarithmic contribution in $\Lambda$, namely:
\begin{equation}
    \Xi=-\mu.\label{DR5DCS:Xi_sol_eternal}
\end{equation}
Substituting this value of $\Xi$ into the general solution (\ref{DR5DCS:general_static_q_corr_sol}), we obtain the following eternal black hole solution:
\begin{equation}
    \begin{aligned}
        \mathcal{D}&=1,\\
        \Lambda&=-\mathrm{x}^{2}+\mu+\frac{\varepsilon}{\mu+1}\left(\mathrm{x}-\sqrt{\mu}\right),\\
        \frac{\sigma}{l}&=\frac{1}{2\sqrt{\mu}}\ln\left|\frac{\mathrm{x}-\sqrt{\mu}}{\mathrm{x}+\sqrt{\mu}}\right|\\
        &\hspace{1cm}+\frac{\varepsilon}{4\mu(\mu+1)}\left(\ln\left|\frac{\mathrm{x}-\sqrt{\mu}}{\mathrm{x}+\sqrt{\mu}}\right|-\frac{\mathrm{x}-\sqrt{\mu}}{\mathrm{x}+\sqrt{\mu}}\right).
    \end{aligned}\label{DR5DCS:eternal_bh_sol}
\end{equation}

We can now straightforwardly determine the event horizon by solving $\Lambda=0$. One observes that the integration constant in the $\Xi$-dependent term of Eq.~(\ref{DR5DCS:general_static_q_corr_sol}) is fixed such that the quantum-corrected horizon coincides with the classical one, $\mathrm{x}_{\mathrm{H}} = \sqrt{\mu}$. We then proceed to evaluate the curvature. A direct calculation gives:
\begin{equation}
    R=\frac{1}{l^{2}}\frac{\mathrm{d}^{2}\Lambda}{\mathrm{dx}^{2}}=-\frac{2}{l^{2}}.
\end{equation}
Therefore, the singularity remains at $\mathrm{x}_{\mathrm{S}}=0$, where the five-dimensional areal radius vanishes. The surface gravity is given by:
\begin{equation}
    \kappa=\frac{1}{2l}\left|\mathcal{D}\frac{\mathrm{d}\Lambda}{\mathrm{dx}}\right|_{\mathrm{H}}=\frac{\sqrt{\mu}}{l}\left[1-\frac{\varepsilon}{2(\mu+1)\sqrt{\mu}}\right].\label{DR5DCS:eternal_Bh_surface_gravity}
\end{equation}

To confirm that the solution (\ref{DR5DCS:eternal_bh_sol}) indeed describes an eternal black hole, we must verify that the quantum fields are prepared in the Hartle-Hawking state. This requirement means that the EMT is normal-ordered in Kruskal coordinates, which are obtained by exponentiating the Eddington-Finkelstein coordinates, using the surface gravity (\ref{DR5DCS:eternal_Bh_surface_gravity}). Employing the definition of $\Xi$ (\ref{HW0}) together with the transformation law for $t_{\pm}$ in Eq.~\eqref{t_change}, we find:
\begin{equation}
    \frac{1}{4l^{2}}\Xi=t_{\pm}(\sigma^{\pm})=-\frac{1}{2}\left(\frac{\mathrm{d}x^{\pm}}{\mathrm{d}\sigma^{\pm}}\right)^{2}D_{x^{\pm}}[\sigma^{\pm}]=-\frac{\kappa^{2}}{4},\label{DR5DCS:hhhhhhhh}
\end{equation}
as $t_{\pm}(x^{\pm})=0$. Therefore, we find $\Xi=-(\kappa l)^{2}$. Since this matches Eq.~(\ref{DR5DCS:Xi_sol_eternal}) up to an $\mathcal{O}(\varepsilon)$ difference that enters the backreaction only at second order, the solution (\ref{DR5DCS:eternal_bh_sol}) indeed describes an eternal black hole. We now examine the singular behavior of the tortoise coordinate. Using the surface gravity in Eq.~(\ref{DR5DCS:eternal_Bh_surface_gravity}) leads to:
\begin{equation}
    \sigma=\frac{1}{2\kappa}\left[\ln\left|\frac{\mathrm{x}-\sqrt{\mu}}{\mathrm{x}+\sqrt{\mu}}\right|-\frac{\varepsilon}{2(\mu+1)\sqrt{\mu}}\frac{\mathrm{x}-\sqrt{
    \mu}}{\mathrm{x}+\sqrt{\mu}}\right].\label{DR5DCS:Q_corr_Eternal_tortoise_coordinate}
\end{equation}
In the general static quantum-corrected solution (\ref{DR5DCS:general_static_q_corr_sol}), the $\Xi$-dependent term in the tortoise coordinate is chosen so that there is a single logarithmic pole exactly at the quantum-corrected event horizon $\mathrm{x}_{\mathrm{H}}=\sqrt{\mu}$, where the metric-function correction vanishes.

The same solution can be derived from the general quantum-corrected configuration (\ref{DR5DCS:metric_sol}-\ref{DR5DCS:tortoise_coord_sol}) by explicitly evaluating the integrals $\mathrm{I}$ and $\mathrm{I}'$. In this setting, the solution is given by $(\mathrm{F}^{+},\mathrm{F}^{-},\mu,-\frac{\mu}{4l^{2}},-\frac{\mu}{4l^{2}})$. Care is required since these integrals are defined only up to arbitrary functions, which must be fixed by substituting the solution back into the original equations of motion.

There is one more suitability that must be addressed here. As the eternal black hole solution exhibits both ingoing and outgoing Hawking radiation flux, one must impose the appropriate transparent boundary conditions at the AdS boundary, as Hawking quanta reach the boundary in finite time (see App.~\ref{Sec:DR5DCS:conf_diag_BTZ}). Then, the quanta may escape into the bath region where they are collected. This bath region should be a weakly gravitating region corresponding to a patch of Minkowski space. Therefore, the correct prescription is to attach these bath regions along the AdS boundary. Without them, the Penrose diagram of the eternal black hole is effectively the same as the diagram for the classical BTZ black hole shown in Fig.~\ref{fig:BTZ_eternal_diagram}.
\section{Evaporating black hole scenario}\label{Sec:DR5DCS:evap_bh}

The evaporating black hole scenario covers both the gravitational collapse forming the black hole and its subsequent Hawking-radiation-driven evaporation. We use the framework defined in \cite{DREH2}, adapted to an asymptotically AdS spacetime.

In Sec.~\ref{Sec:DR5DCS_class_collapse}, we studied purely classical gravitational collapse, and in Sec.~\ref{Sec:DR5DCS_class_collapse_conformal_diagram} we constructed its conformal diagram. We now extend this to the quantum-corrected case. Including the back-reaction of quantum fields on the classical geometry yields an evaporating black hole. As in the BPP model—and unlike the DREH model—the initial spacetime cannot be the AdS vacuum. We therefore use the quantum-corrected AdS spacetime defined in Eq.~(\ref{DR5DCS:q_corr_AdS_vacuum}). For an evaporating black hole, the relevant vacuum is the Unruh state, defined by $t_{\pm}(\sigma^{\pm})=0$. Although the initial spacetime has zero energy flux at infinity, a nonzero outgoing flux reaches the timelike AdS conformal boundary after the black hole forms. Therefore, we attach a bath region along the AdS boundary and impose transparent boundary conditions there, allowing quanta to escape into the bath.

\begin{figure}[hptb]
    \includegraphics[width=0.3\textwidth]{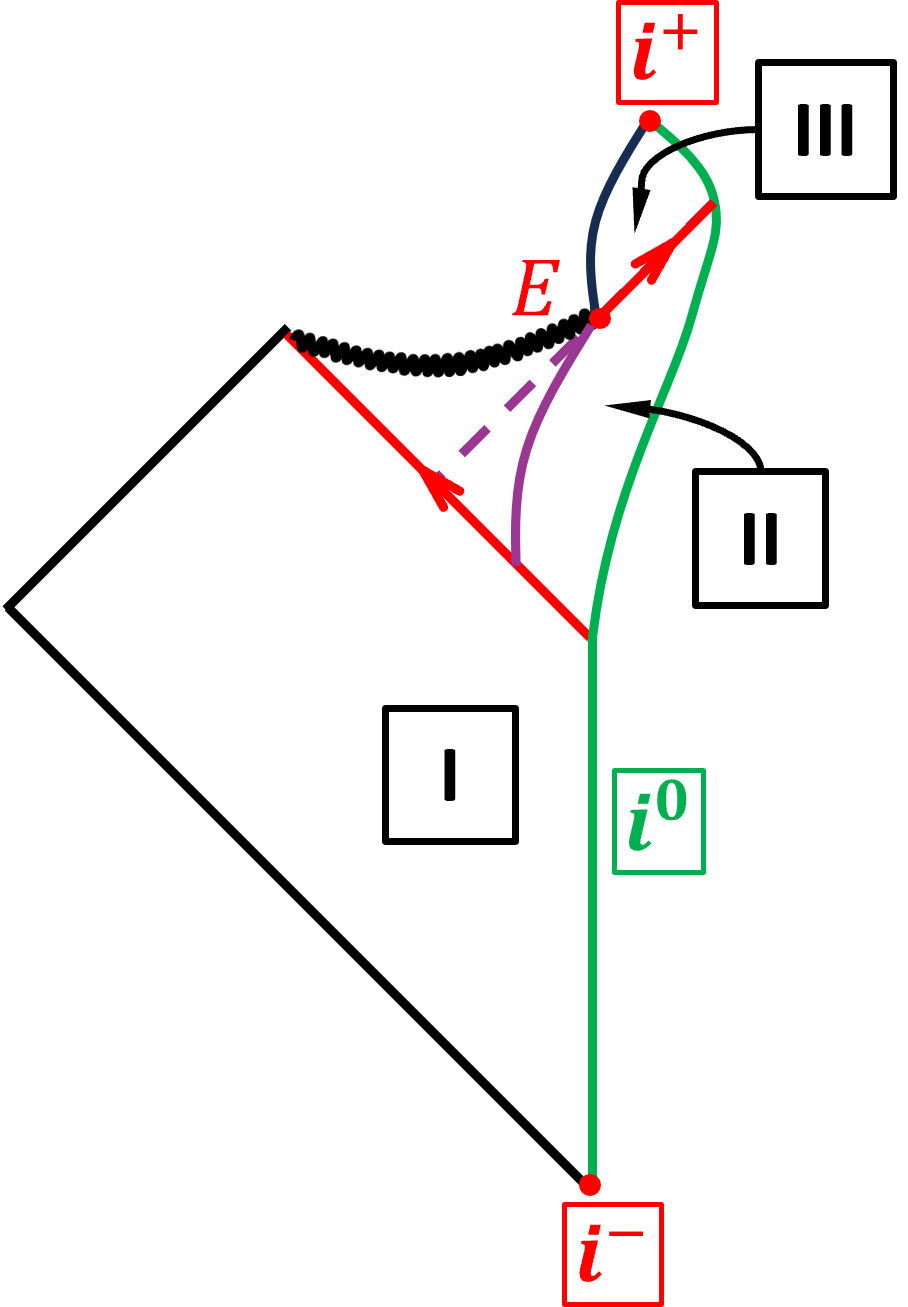}
    \caption{Penrose diagram of the quantum-corrected gravitational collapse for the BTZ black hole. The key difference from Fig.~\ref{fig:BTZ_conformal_diagram} is the presence of region III, which describes spacetime after the black hole has completely evaporated. Because the geometry is not static, it has an apparent horizon, depicted by a solid purple line. The dashed purple line denotes the event horizon as before. The two horizons and the singularity all meet at the evaporation endpoint, labeled E.}\label{fig:BTZ_q_corr_conformal_diagram}
\end{figure}

The quantum-corrected collapse scenario is shown in Fig.~\ref{fig:BTZ_q_corr_conformal_diagram}. Before black hole formation, we use the Eddington–Finkelstein gauge, i.e., the $\sigma^{\pm}$ coordinates of solution (\ref{DR5DCS:q_corr_AdS_vacuum}), for which the solution is $(-1,1,\varepsilon C_{0},0,0)$. In region II, the solution in the common $\sigma^{\pm}$ chart is $(-1,\mathrm{F}^{-},\mu,0,t_{-}(\hat{\sigma}^{-}))$. We must therefore determine $t_{\pm}(\hat{\sigma}^{\pm})$ via the transformation law \eqref{t_change}, with the Schwarzian derivative defined in Eq.~\eqref{t_pm_trans}. We use the classical coordinate map \eqref{2D_dil_grav:coord_trans} with $\mathrm{F}^{\pm}$ from Eq.~\eqref{DR5DCS:class_collapse_coordinate_trans}, since $t_{\pm}$ enter Eq.~\eqref{DR5DCS_Eq1} multiplied by $\varepsilon$. This gives
\begin{equation}
    t_{+}(\hat{\sigma}^{+})=0,\hspace{5mm}t_{-}(\hat{\sigma}^{-})=-\frac{\mu}{4l^{2}}.\label{DR5DCS:t_pm_hat}
\end{equation}

Region III in Fig.~\ref{fig:BTZ_q_corr_conformal_diagram} represents a proposed static end-state whose existence is examined below. With all necessary ingredients specified, the next task is to determine $\theta$, whose general expression is given in Eq.~(\ref{QR6}). This solution, however, is only fixed up to the integral $\mathrm{I}$ in Eq.~(\ref{I_deff_DR5DCS}). The problem therefore reduces to computing these integrals for the particular choice (\ref{DR5DCS:t_pm_hat}). Because $t_{+}=0$, the integral $\mathrm{I}_{+}$ vanishes, leaving us solely with the integral $\mathrm{I}_{-}$:
\begin{equation}
    \mathrm{I}=\int\frac{\mathrm{d}\sigma^{-}}{\mathrm{F}^{-}}\frac{1}{\mathrm{x}^{2}-\mu}\int\frac{\mathrm{d}\sigma^{-}}{\mathrm{F}^{-}}t_{-}(\hat{\sigma}^{-}).
\end{equation}
We begin by computing the inner integral. Upon applying the substitution in (\ref{DR5DCS:class_collapse_coordinate_trans}), the resulting integral evaluates to:
\begin{equation}
    \int\frac{\mathrm{d}\sigma^{-}}{\mathrm{F}^{-}}t_{-}(\hat{\sigma}^{-})=\frac{\sqrt{\mu}}{4l}\ln\left|\frac{1+\hat{\mathrm{x}}\sqrt{\mu}}{1-\hat{\mathrm{x}}\sqrt{\mu}}\right|\equiv\frac{1}{4l}\mathrm{F}(\hat{\mathrm{x}}),
\end{equation}
where we have defined an additional function $\mathrm{F}(\hat{\mathrm{x}})$. Unlike in the DREH model \cite{DREH2}, $\hat{\mathrm{x}}$ can be expressed in terms of the elementary functions of $\mathrm{x}$ and $\delta$. As a result, the integral $\mathrm{I}$ simplifies to:
\begin{widetext}
\begin{equation}
    \begin{aligned}
        \mathrm{I}=\frac{\mathrm{x}}{\mathrm{x}^{2}-\mu}\frac{1}{4\sqrt{\mu}}\ln\left|\frac{\mathrm{x}-\sqrt{\mu}}{\mathrm{x}+\sqrt{\mu}}\right|+\frac{1}{16\mu}\ln^{2}\left|\frac{\mathrm{x}-\sqrt{\mu}}{\mathrm{x}+\sqrt{\mu}}\right|+\frac{1}{4}\frac{1}{\mathrm{x}^{2}-\mu}-(\mu+1)\mathcal{D}_{1}(\mathrm{x})\ln\delta,
    \end{aligned}
\end{equation}
where the function $\mathcal{D}_{1}$ is defined in Eq.~(\ref{D_sol_DR5DCS}). Plugging this expression into the solution for $\theta$ in Eq.~(\ref{QR6}) yields:
\begin{equation}
    \begin{aligned}
        \frac{\theta}{\mathrm{x}^{2}-\mu}=\frac{1}{2l}\left(\int\mathrm{d}\sigma^{+}\frac{\mathrm{G}^{+}}{\mathrm{F}^{+2}}+\int\mathrm{d}\sigma^{-}\frac{\mathrm{G}^{-}}{\mathrm{F}^{-2}}\right)&+\frac{1}{4(\mu+1)}\left[\frac{1}{4\mu}\ln^{2}\left|\frac{\mathrm{x}-\sqrt{\mu}}{\mathrm{x}+\sqrt{\mu}}\right|+\frac{1}{\mathrm{x}^{2}-\mu}\right]-\mathcal{D}_{1}(\mathrm{x})\left(\ln\delta+C\frac{\mu+1}{\mu}\right).
    \end{aligned}\label{SSR1}
\end{equation}
The metric correction $\alpha$ can be obtained directly from the Equation of motion (\ref{QR2}). The resulting expression is:
\begin{equation}
    (\mathrm{x}^{2}-\mu)\left[2\alpha+\frac{\mathrm{G}^{+}}{\mathrm{F}^{+}}+\frac{\mathrm{G}^{-}}{\mathrm{F}^{-}}\right]-2\mathrm{x}\theta=\frac{1}{2(\mu+1)}\left[\frac{\mathrm{x}^{2}-\mu}{2\sqrt{\mu}}\ln\left|\frac{\mathrm{x}-\sqrt{\mu}}{\mathrm{x}+\sqrt{\mu}}\right|-\mathrm{x}\right]-\frac{\mu}{\mu+1}\ln\delta-C.\label{SSR2}
\end{equation}
Eqs.~(\ref{SSR1}) and (\ref{SSR2}) describe the quantum modifications of the tortoise coordinate and of the metric solutions, respectively. Hence, the final form of the solution can be written as:
\begin{align}
    &\mathrm{F}^{+}\mathrm{F}^{-}e^{2\rho}=-\mathrm{x}^{2}+\mu-\frac{\varepsilon}{\mu+1}\left[\frac{\mathrm{x}^{2}-\mu}{4\sqrt{\mu}}\ln\left|\frac{\mathrm{x}-\sqrt{\mu}}{\mathrm{x}+\sqrt{\mu}}\right|-\frac{\mathrm{x}}{2}\right]+\varepsilon\left(\frac{\mu}{\mu+1}\ln\delta+C\right),\label{SSR_rho_sol}\\
    &\frac{\hat{\sigma}}{l}=\frac{1}{2\sqrt{\mu}}\ln\left|\frac{\mathrm{x}-\sqrt{\mu}}{\mathrm{x}+\sqrt{\mu}}\right|-\frac{\varepsilon}{4(\mu+1)}\left[\frac{1}{4\mu}\ln^{2}\left|\frac{\mathrm{x}-\sqrt{\mu}}{\mathrm{x}+\sqrt{\mu}}\right|+\frac{1}{\mathrm{x}^{2}-\mu}\right]+\varepsilon\mathcal{D}_1{}\left(\ln\delta+C\frac{\mu+1}{\mu}\right).\label{SSR_x_sol}
\end{align}
\end{widetext}

Eqs.~(\ref{SSR_rho_sol}) and (\ref{SSR_x_sol}) describe a family of evaporating black hole solutions specified by a constant $C$ and by the coordinate transformation $\mathrm{F}^{-}$. The transformation $\mathrm{F}^{+}$ cannot vary across the ingoing shockwave hypersurface. The values of $C$ and $\mathrm{F}^{-}$ are uniquely determined once the continuity conditions are enforced.

\subsection{Evaporating black hole solution}

In this subsection, we identify the specific solution among (\ref{SSR_rho_sol}-\ref{SSR_x_sol}) that remains continuously connected to the quantum-corrected AdS vacuum solution across the ingoing shockwave hypersurface. In region I, the solution is provided by Eq.~(\ref{DR5DCS:q_corr_AdS_vacuum}). For clarity, we rewrite it here:
\begin{equation}
    e^{2\rho}=\mathrm{x}^{2}-\varepsilon\mathrm{x}-\varepsilon C_{0},\hspace{1mm}-\frac{1}{\mathrm{x}}-\frac{\varepsilon}{2\mathrm{x}^{2}}-\frac{\varepsilon C_{0}}{3\mathrm{x}^{3}}=-\ln\delta+\hat{\mathrm{x}},\label{SSR0}
\end{equation}
where we have retained the constant $C_{0}$, which is linked to the mass of the spacetime in region I. We keep this constant as a diagnostic tool to monitor the energy balance in the model. Nonetheless, from a physical standpoint we must set $C_{0}=0$, because the initial spacetime is required to be massless. Let us now determine the metric and the dilaton field along the ingoing shockwave, that is, on the $\delta=1$ hypersurface. They are given by:
\begin{equation}
    e^{2\rho}\bigg{|}_{\delta=1}=\frac{1}{\hat{\mathrm{x}}^{2}}-\frac{\varepsilon C_{0}}{3},\hspace{2mm}\mathrm{x}\bigg{|}_{\delta=1}=-\frac{1}{\hat{\mathrm{x}}}\left[1-\frac{\varepsilon}{2}\hat{\mathrm{x}}+\frac{\varepsilon C_{0}}{3}\hat{\mathrm{x}}^{2}\right].\label{SSR3}
\end{equation}

The coordinate transformation $\mathrm{F}^{-}$ can now be straightforwardly determined by imposing continuity of the metric across the $\delta=1$ hypersurface. In this limit, Eq.~(\ref{SSR_rho_sol})  reduces to:
\begin{equation}
    \mathrm{F}^{-}e^{2\rho}=\mathrm{x}^{2}-\mu-\varepsilon C+\frac{\varepsilon}{\mu+1}\left[\frac{\mathrm{x}^{2}-\mu}{4\sqrt{\mu}}\ln\left|\frac{\mathrm{x}-\sqrt{\mu}}{\mathrm{x}+\sqrt{\mu}}\right|-\frac{\mathrm{x}}{2}\right].
\end{equation}
After inserting Eq.~(\ref{SSR3}), we arrive at the explicit expression for $\mathrm{F}^{-}=\mathrm{F}^{-}(\hat{\mathrm{x}})$:
\begin{align}
    \mathrm{F}^{-}=1&-\left(\mu+\varepsilon(C-C_{0})\right)\hat{\mathrm{x}}^{2}-\varepsilon\hat{\mathrm{x}}-\frac{\varepsilon\mu C_{0}}{3}\hat{\mathrm{x}}^{4}\nonumber\\
    &+\frac{\varepsilon}{\mu+1}\left[\frac{1-\mu\hat{\mathrm{x}}^{2}}{4\sqrt{\mu}}\ln\left|\frac{1+\hat{\mathrm{x}}\sqrt{\mu}}{1-\hat{\mathrm{x}}\sqrt{\mu}}\right|+\frac{\hat{\mathrm{x}}}{2}\right].\label{SSR4}
\end{align}

Next, we enforce the "$++$" equation continuity condition, which takes the following form:
\begin{equation}
    \left[\left(\mathrm{x}^{2}+1-\frac{1}{2}l^{2}\left(\nabla\mathrm{x}\right)^{2}\right)\partial_{+}\mathrm{x}+\varepsilon\partial_{+}\rho\right]^{>}_{<}=-\frac{M}{6k\pi^{2}}\bigg{|}_{x^{+}=x^{+}_{0}},\label{SSR5}
\end{equation}
where $>$ and $<$ refer to the sides of region II and region I relative to the $\delta=1$ hypersurface. Upon substituting solution (\ref{SSR0}) in region I and solutions (\ref{SSR_rho_sol}-\ref{SSR_x_sol}) in region II, Eq.~(\ref{SSR5}) simplifies to:
\begin{equation}
    \mu(\mu+2)+2\varepsilon\left((\mu+1)C-C_{0}\right)=\frac{2Ml}{3k\pi^{2}}\hspace{1mm}\Longrightarrow\hspace{1mm}C=\frac{C_{0}}{\mu+1},\label{C_sol}
\end{equation}
where we have employed the classical relation (\ref{DR5DCS:mu_mass_relation}) connecting the mass to the parameter $\mu$. Now that both $\mathrm{F}^{-}$ and $C$ are fixed, we proceed to evaluate the $\hat{\sigma}^{-}$ coordinate. A straightforward integration gives:
\begin{widetext}
\begin{equation}
    \begin{aligned}
        \frac{\sigma_{0}^{+}-\hat{\sigma}^{-}}{2l}=\frac{1}{2\sqrt{\mu}}\ln\left|\frac{1+\hat{\mathrm{x}}\sqrt{\mu}}{1-\hat{\mathrm{x}}\sqrt{\mu}}\right|&-\frac{\varepsilon}{4(\mu+1)}\left[\frac{1}{4\mu}\ln^{2}\left|\frac{1+\hat{\mathrm{x}}\sqrt{\mu}}{1-\hat{\mathrm{x}}\sqrt{\mu}}\right|+\frac{\hat{\mathrm{x}}^{2}}{1-\mu\hat{\mathrm{x}}^{2}}\right]+\frac{\varepsilon}{2}\frac{\hat{\mathrm{x}}^{2}}{1-\mu\hat{\mathrm{x}}^{2}}\\
        &\hspace{2cm}+\frac{\varepsilon C_{0}}{3\mu}\left[(1-2\mu)\mathcal{D}_{1}\left(-\frac{1}{\hat{\mathrm{x}}}\right)-\frac{1}{2\sqrt{\mu}}\ln\left|\frac{1+\hat{\mathrm{x}}\sqrt{\mu}}{1-\hat{\mathrm{x}}\sqrt{\mu}}\right|+\hat{\mathrm{x}}\right].
    \end{aligned}\label{DR5DCS:sigma^-_hat_q_corr}
\end{equation}
Hence, the solution describing an evaporating black hole can be written as:
\begin{align}
    &\mathrm{F}^{+}\mathrm{F}^{-}e^{2\rho}=-\mathrm{x}^{2}+\mu+\frac{\varepsilon}{\mu+1}\left[\mu\ln\delta+C_{0}-\frac{\mathrm{x}^{2}-\mu}{4\sqrt{\mu}}\ln\left|\frac{\mathrm{x}-\sqrt{\mu}}{\mathrm{x}+\sqrt{\mu}}\right|+\frac{\mathrm{x}}{2}\right],\label{DR5DCS:evap_bh_rho_sol}\\
    &\frac{1}{2\sqrt{\mu}}\ln\left|\frac{\mathrm{x}-\sqrt{\mu}}{\mathrm{x}+\sqrt{\mu}}\right|-\frac{\varepsilon}{4(\mu+1)}\left[\frac{1}{4\mu}\ln^{2}\left|\frac{\mathrm{x}-\sqrt{\mu}}{\mathrm{x}+\sqrt{\mu}}\right|+\frac{1}{\mathrm{x}^{2}-\mu}\right]+\frac{\varepsilon}{\mu}\left(\mu\ln\delta+C_{0}\right)\mathcal{D}_1(\mathrm{x})\nonumber\\
    &\hspace{1.5cm}=-\ln\delta+\frac{1}{2\sqrt{\mu}}\ln\left|\frac{1+\hat{\mathrm{x}}\sqrt{\mu}}{1-\hat{\mathrm{x}}\sqrt{\mu}}\right|-\frac{\varepsilon}{4(\mu+1)}\left[\frac{1}{4\mu}\ln^{2}\left|\frac{1+\hat{\mathrm{x}}\sqrt{\mu}}{1-\hat{\mathrm{x}}\sqrt{\mu}}\right|+\frac{\hat{\mathrm{x}}^{2}}{1-\mu\hat{\mathrm{x}}^{2}}\right]+\frac{\varepsilon}{2}\frac{\hat{\mathrm{x}}^{2}}{1-\mu\hat{\mathrm{x}}^{2}}\nonumber\\
    &\hspace{8cm}+\frac{\varepsilon C_{0}}{3\mu}\left[(1-2\mu)\mathcal{D}_{1}\left(-\frac{1}{\hat{\mathrm{x}}}\right)-\frac{1}{2\sqrt{\mu}}\ln\left|\frac{1+\hat{\mathrm{x}}\sqrt{\mu}}{1-\hat{\mathrm{x}}\sqrt{\mu}}\right|+\hat{\mathrm{x}}\right].\label{DR5DCS:evap_bh_x_sol}
\end{align}
\end{widetext}
The solution takes the form \[\left(-1,\mathrm{F}^{-},\sqrt{1+\frac{2Ml}{3k\pi^{2}}}-1+\frac{\varepsilon C_{0}}{\mu+1},0,-\frac{\mu}{4l^{2}}\right),\] where $\mathrm{F}^{-}$ is defined in Eq.~(\ref{SSR4}). One can readily verify that Eq.~(\ref{DR5DCS:evap_bh_x_sol}) remains valid on the $\delta=1$ hypersurface. Substituting the expression for $\mathrm{x}$ from Eq.~(\ref{SSR3}) and expanding the left-hand side in powers of $\varepsilon$, we find that it coincides with the right-hand side, as a function of $\hat{\mathrm{x}}$.

\subsection{Evaporation adapted form of the solution}

In this subsection, we recast the solution (\ref{DR5DCS:evap_bh_rho_sol})-(\ref{DR5DCS:evap_bh_x_sol}) into a form that is manifestly well defined on the classical horizon. The metric in Eq.~(\ref{DR5DCS:evap_bh_rho_sol}) is already well defined at the horizon. The tortoise coordinate (\ref{DR5DCS:evap_bh_x_sol}), however, does not display the well behavior there. It should exhibit a pole along a well defined hypersurface, but in its current form of the solution, one cannot readily find that hypersurface. Our goal in this section is to resolve this issue. For convenience, we set $C_{0}=0$. We begin by evaluating the derivatives of the dilaton field, which are:

\begin{align}
    \partial_{+}\mathrm{x}&=\frac{1}{2l}\left[\mathrm{x}^{2}-\tilde{\mu}-\frac{\varepsilon}{\mu+1}\mathrm{x}\right],\label{ARR1}\\
    \partial_{-}\mathrm{x}&=-\frac{1}{2l\mathrm{F}^{-}}\bigg[\mathrm{x}^{2}-\tilde{\mu}\nonumber\\
    &\hspace{1cm}+\frac{\varepsilon}{\mu+1}\left(\frac{\mathrm{x}^{2}-\mu}{4\sqrt{\mu}}\ln\left|\frac{\mathrm{x}-\sqrt{\mu}}{\mathrm{x}+\sqrt{\mu}}\right|-\frac{\mathrm{x}}2{}\right)\bigg],
\end{align}
where we have defined the reduced parameter $\tilde{\mu}$ as follows:
\begin{equation}
    \tilde{\mu}=\mu+\frac{\varepsilon}{\mu+1}\bigg{(}\mu\ln\delta+C_{0}\bigg{)}.\label{mu_tilda_deff}
\end{equation}

Next, we define a new quantity $\mathrm{y}=\mathrm{x}/\sqrt{\tilde{\mu}}$. Our goal is to determine a function $\mathcal{J}(\mathrm{y})$ such that $\partial_{+}\!\left(\mathcal{J}(\mathrm{y})/\sqrt{\tilde{\mu}}\right)=\frac{1}{2l}$. Using Eq.~\eqref{ARR1}, we obtain the following first-order differential equation for $\mathcal{J}$:
\begin{equation}
    \left[\mathrm{y}^{2}-1-\frac{\varepsilon\,\mathrm{y}}{2(\mu+1)\sqrt{\mu}}\right]\frac{\mathrm{d}\mathcal{J}}{\mathrm{d}\mathrm{y}}+\frac{\varepsilon\mathcal{J}}{2(\mu+1)\sqrt{\mu}}=1.
\end{equation}
The general form of the solution to this equation of motion is given by:
\begin{equation}
    \mathcal{J}(\mathrm{y})=\frac{2(\mu+1)\sqrt{\mu}}{\varepsilon}\left(1-e^{-f(\mathrm{y})}\right)+Se^{-f(\mathrm{y})},\label{J_sol}
\end{equation}
where $S$ denotes an arbitrary constant, and the function $f(\mathrm{y})$ is defined as:
\begin{align}
    f(\mathrm{y})&=\frac{\varepsilon}{2(\mu+1)\sqrt{\mu}}\int\frac{\mathrm{dy}}{\mathrm{y}^{2}-1-\frac{\varepsilon}{2(\mu+1)\sqrt{\mu}}\mathrm{y}}\nonumber\\
    &=\frac{\varepsilon}{2(\mu+1)\sqrt{\mu}}\frac{1}{\mathrm{y}_{+}-\mathrm{y}_{-}}\ln\left|\frac{\mathrm{y}-\mathrm{y}_{+}}{\mathrm{y}-\mathrm{y}_{-}}\right|,\label{DR5DCS:function:f(y)}
\end{align}
where $\mathrm{y}_{\pm}$ are the solutions of the quadratic equation, given by:
\begin{equation}
    \mathrm{y}_{\pm}=\pm1+\frac{\varepsilon}{4(\mu+1)\sqrt{\mu}}.\label{korenovi:y_pm}
\end{equation}
We have expanded the roots of this quadratic equation to first order in $\varepsilon$. For the consistency check, we expand the function $\mathcal{J}$ (\ref{J_sol}) to first order in $\varepsilon$:
\begin{widetext}
\begin{align}
    \frac{\mathcal{J}(\mathrm{y})}{\sqrt{\tilde{\mu}}}&=\frac{1}{2\sqrt{\mu}}\ln\left|\frac{\mathrm{x}-\sqrt{\mu}}{\mathrm{x}+\sqrt{\mu}}\right|-\frac{\varepsilon}{4(\mu+1)}\left[\frac{1}{4\mu}\ln^{2}\left|\frac{\mathrm{x}-\sqrt{\mu}}{\mathrm{x}+\sqrt{\mu}}\right|+\frac{1}{\mathrm{x}^{2}-\mu}\right]+\frac{\varepsilon}{\mu}\left(\mu\ln\delta+C_{0}\right)\mathcal{D}_1(\mathrm{x})\nonumber\\
    &\hspace{8cm}+\frac{S}{\sqrt{\tilde{\mu}}}\left[1-\frac{\varepsilon}{4\sqrt{\mu}(\mu+1)}\ln\left|\frac{\mathrm{x}-\sqrt{\mu}}{\mathrm{x}+\sqrt{\mu}}\right|\right].
\end{align}
\end{widetext}
We therefore find that the functional $\mathcal{J}$ correctly reproduces the left-hand side of the solution (\ref{DR5DCS:evap_bh_x_sol}) for the dilaton field in the case $S=0$. Next, we impose $C_{0}=0$ and likewise recast the right-hand side of that equation:
\begin{equation}
    \frac{1}{\sqrt{\tilde{\mu}}}\mathcal{J}\left(\frac{\mathrm{x}}{\sqrt{\tilde{\mu}}}\right)=-\ln\delta+\frac{1}{\sqrt{\mu}}\mathcal{J}\left(-\frac{1}{\hat{\mathrm{x}}\sqrt{\bar{\mu}}}\right),\label{DR5DCS:y_sol_eq}
\end{equation}
where $\bar{\mu}=\mu\left(1+\varepsilon\hat{\mathrm{x}}\right)$.

Thus, the appropriate pole in the dilaton solution is determined by the pole of the $\mathcal{J}$ function, namely $\mathrm{y}=\mathrm{y}_{+}=1+\frac{\varepsilon}{4(\mu+1)\sqrt{\mu}}$, expanded to first order in $\varepsilon$. We now examine the behavior of the solution in the vicinity of the classical horizon, that is, for $\mathrm{y}=1+\frac{\varepsilon}{4(\mu+1)\sqrt{\mu}}\eta$ and $-\frac{1}{\hat{\mathrm{x}}\sqrt{\bar{\mu}}}=1+\frac{\varepsilon}{4(\mu+1)\sqrt{\mu}}\vartheta$. Eq.~\eqref{DR5DCS:y_sol_eq} can be recast within this near-horizon approximation in the following form:
\begin{equation}
    \left(\frac{\tilde{\mu}}{\mu}\right)^{\frac{2(\mu+1)\sqrt{\mu}}{\varepsilon}}\left|\frac{\mathrm{y}-\mathrm{y}_{+}}{\mathrm{y}-\mathrm{y}_{-}}\right|=\left|\frac{-\frac{1}{\hat{\mathrm{x}}\sqrt{\bar{\mu}}}-\mathrm{y}_{+}}{-\frac{1}{\hat{\mathrm{x}}\sqrt{\bar{\mu}}}-\mathrm{y}_{-}}\right|,\label{DR5DCS:y_sol_eq_1}
\end{equation}
where the implication follows after raising the equation to the power $-\frac{2(\mu+1)\sqrt{\mu}}{\varepsilon}$. Because both sides of the equation are already of order $\varepsilon$, we can safely take the limit $\varepsilon\to0$ in the remaining parts of the equation. This leads to:
\begin{equation}
    \left|\frac{\vartheta-1}{\eta-1}\right|=\left(1+\frac{\varepsilon}{\mu+1}\ln\delta\right)^{\frac{2(\mu+1)\sqrt{\mu}}{\varepsilon}}\Longrightarrow\left|\frac{\vartheta-1}{\eta-1}\right|=\delta^{2\sqrt{\mu}}.\label{DR5DCS:y_sol_eq_2}
\end{equation}
Here, the final result arises from taking the limit $\varepsilon \to 0$ on the right-hand side.

\subsection{The end-state of black hole evolution}\label{Sec:end_state_evap}

In the previous subsections evaporating black hole has been found, which resides in region II of the spacetime illustrated in Fig.~\ref{fig:BTZ_q_corr_conformal_diagram}. The final state of black hole evaporation characterizes both the quantum matter fields in region III and ultimately the geometry of region III. To investigate this end-state, we must first establish that region III indeed exists. The evaporation process terminates when the singularity intersects the apparent horizon. Consequently, we must first identify the hypersurfaces corresponding to the apparent horizon and the singularity. The apparent horizon is specified by the condition $\partial_{+}e^{-3\phi}=0$. Employing Eq.~(\ref{ARR1}), we obtain:
\begin{equation}
    \mathrm{x}_{\mathrm{AH}}^{2}=\mu\left[1+\frac{\varepsilon}{\mu+1}\left(\ln\delta+\frac{C_{0}}{\mu}+\frac{1}{\sqrt{\mu}}\right)\right].\label{DR5DCS:x_AH_q_corr}
\end{equation}
For $\delta\approx1$, the apparent horizon lies close to the classical horizon. As $\delta$ decreases, however, $\ln\delta$ becomes more negative, which in turn reduces the radius of the apparent horizon. Consequently, at late times (corresponding to smaller values of $\delta$), it approaches the classical singularity. This is the desired behavior from the standpoint of black hole evaporation, as it indicates that the black hole shrinks over time. Because the apparent horizon initially appears near the classical horizon, coinciding with it at zeroth order in $\varepsilon$, it is more conveniently described in the $\mathrm{y}$ coordinate:
\begin{equation}
    \mathrm{y}_{\mathrm{AH}}=\sqrt{1+\frac{\varepsilon}{(\mu+1)\sqrt{\mu}}}.\label{DR5DCS:y_AH_q_corr}
\end{equation}
We observe that, in this $\mathrm{y}$ coordinate, the apparent horizon remains at a fixed value. However, to determine the position of the endpoint of evaporation, i.e. $(\delta_{\mathrm{E}},\hat{\mathrm{x}}_{\mathrm{E}})$, we extrapolate the squared apparent-horizon radius in Eq.~\eqref{DR5DCS:x_AH_q_corr}, obtained directly from $\partial_{+}\mathrm{x}=0$, to its first zero.

Next, we express the apparent horizon in terms of the $\hat{\mathrm{x}}$ coordinate. For this purpose, we employ Eq.~(\ref{DR5DCS:y_sol_eq_2}), noting that both $\mathrm{y}$ and $-1/(\hat{\mathrm{x}}\sqrt{\bar{\mu}})$ lie close to the classical horizon. After some algebraic manipulation, we obtain:
\begin{equation}
    -\frac{1}{\hat{\mathrm{x}}_{\mathrm{AH}}}=\sqrt{\mu}-\frac{\varepsilon}{2}+\frac{\varepsilon}{4(\mu+1)}\left(1+\delta^{2\sqrt{\mu}}_{\mathrm{AH}}\right),\label{DR5DCS:x_hat_AH_q_corr}
\end{equation}
where we have used the fact that $\eta = 2$ for $\mathrm{y}_{\mathrm{AH}}$.

A detailed analysis reveals that the scalar curvature receives no quantum corrections at first order, so we have $R = -2/l^{2}$. Because $l\mathrm{x}$ is the five-dimensional areal radius, the singularity remains located at $\mathrm{x}_{\mathrm{S}} = 0$, or, equivalently, at $\mathrm{y}_{\mathrm{S}} = 0$. Inserting $\mathrm{y}_{\mathrm{S}} = 0$ into Eq.~(\ref{DR5DCS:y_sol_eq_1}) gives:
\begin{equation}
    \hat{\mathrm{x}}_{\mathrm{S}}\sqrt{\mu}+\frac{\varepsilon\sqrt{\mu}}{2}\hat{\mathrm{x}}^{2}_{\mathrm{S}}=\frac{\mathrm{y}_{+}\left(1+\frac{\varepsilon}{\mu+1}\ln\delta_{\mathrm{S}}\right)^{\frac{2(\mu+1)\sqrt{\mu}}{\varepsilon}}+\mathrm{y}_{+}^{-1}}{\left(1+\frac{\varepsilon}{\mu+1}\ln\delta_{\mathrm{S}}\right)^{\frac{2(\mu+1)\sqrt{\mu}}{\varepsilon}}-1},\label{DR5DCS:x_S_q_corr}
\end{equation}
where $\mathrm{y}_{+}$ is defined in Eq.~(\ref{korenovi:y_pm}). In the limit $\varepsilon\to0$, the singular line reduces to the classical one given in Eq.~(\ref{CD2}). This provides a straightforward consistency test of our perturbative method. An analogous statement holds for the quantum-corrected spatial infinity hypersurface $i^{0}$, which is given by:
\begin{equation}
    \hat{\mathrm{x}}_{i^{0}}\sqrt{\mu}+\frac{\varepsilon\sqrt{\mu}}{2}\hat{\mathrm{x}}^{2}_{i^{0}}=\frac{\left(1+\frac{\varepsilon}{\mu+1}\ln\delta_{i^{0}}\right)^{\frac{2(\mu+1)\sqrt{\mu}}{\varepsilon}}-1}{\mathrm{y}_{+}+\mathrm{y}_{+}^{-1}\left(1+\frac{\varepsilon}{\mu+1}\ln\delta_{i^{0}}\right)^{\frac{2(\mu+1)\sqrt{\mu}}{\varepsilon}}}.\label{DR5DCS:x_i^0_q_corr}
\end{equation}
Equations~\eqref{DR5DCS:x_S_q_corr} and \eqref{DR5DCS:x_i^0_q_corr} are formal extensions of Eq.~\eqref{DR5DCS:y_sol_eq_1} beyond the near-horizon regime and are used here only to check the classical limit. More generally, we take $\mathrm{x}_{\mathrm{S}}=0$ to be a singularity location.

\subsubsection{The end-point of the evaporation}

The cosmic censorship conjecture \cite{Kerol} rules out the occurrence of naked singularities. In the present context, the singularity becomes naked once it intersects the apparent horizon hypersurface. The intersection point is referred to as the end-point of the evaporation. By setting $\mathrm{x}_{\mathrm{AH}}=\mathrm{x}_{\mathrm{S}}=0$ in Eq.~(\ref{DR5DCS:x_AH_q_corr}), we obtain
\begin{equation}
    \ln\delta_{\mathrm{E}}=-\frac{\mu+1}{\varepsilon}-\frac{C_{0}}{\mu}-\frac{1}{\sqrt{\mu}}.\label{DR5DCS:delta_E}
\end{equation}
Next, we determine the remaining coordinate. Substituting $\ln\delta_{\mathrm{E}}$ directly into (\ref{DR5DCS:x_hat_AH_q_corr}) gives:
\begin{equation}
    \begin{aligned}
        \delta_{\mathrm{E}}&=e^{-\frac{\mu+1}{\varepsilon}-\frac{1}{\sqrt{\mu}}},\\
        \hat{\mathrm{x}}_{\mathrm{E}}&=-\frac{1}{\sqrt{\mu}}\left[1+\frac{\varepsilon}{2\sqrt{\mu}}-\frac{\varepsilon}{4(\mu+1)\sqrt{\mu}}\left(1+\delta_{\mathrm{E}}^{2\sqrt{\mu}}\right)\right].
    \end{aligned}\label{DR5DCS:end-point_of_evap}
\end{equation}
Therefore, the evaporation end-point shows the same type of singular behavior in the limit $\varepsilon\to0$ as in both the BPP model \cite{BPPcolaps} and the DREH model \cite{DREH2}. The event horizon is determined by the condition $\hat{\mathrm{x}}_{\mathrm{H}}=\hat{\mathrm{x}}_{\mathrm{E}}$. Employing Eq.~(\ref{DR5DCS:y_sol_eq_2}), we can express the $\mathrm{y}$-coordinate of the event horizon in terms of $\delta$ as follows:
\begin{equation}
    \mathrm{y}_{\mathrm{H}}=1+\frac{\varepsilon}{4(\mu+1)\sqrt{\mu}}\left(1+\left(\frac{\delta_{\mathrm{E}}}{\delta_{\mathrm{H}}}\right)^{2\sqrt{\mu}}\right).
\end{equation}
The horizon may also be expressed as a dependence of the dilaton field on the $\delta$ coordinate:
\begin{equation}
    \mathrm{x}_{\mathrm{H}}^{2}=\mu\left[1+\frac{\varepsilon}{\mu+1}\left(\ln\delta_{\mathrm{H}}+\frac{1}{2\sqrt{\mu}}\left(1+\left(\frac{\delta_{\mathrm{E}}}{\delta_{\mathrm{H}}}\right)^{2\sqrt{\mu}}\right)\right)\right].\label{DR5DCS:x_H_q_corr}
\end{equation}

At the beginning of the evaporation the event horizon appears near the classical horizon, because in this regime one has $\delta_{\mathrm{E}}\ll\frac{\varepsilon}{\mu+1}\ll1$. In this case, it is simply displaced from the classical horizon by $\frac{\varepsilon}{4(\mu+1)}$. As $\delta$ evolves towards the end-point of the evaporation, $\mathrm{x}_{\mathrm{H}}$ tends to zero. We thus deduce that all three hypersurfaces—the apparent horizon (\ref{DR5DCS:x_AH_q_corr}), the event horizon (\ref{DR5DCS:x_H_q_corr}), and the singularity $\mathrm{x}_{\mathrm{S}}=0$—intersect at the end-point of the evaporation. We now proceed to evaluate the evaporation time, whose leading contribution is:
\begin{equation}
    \Delta t_{\mathrm{E}}=\frac{72\pi^{3}kl}{\hbar}\sqrt{1+\frac{2Ml}{3k\pi^{2}}},
\end{equation}
where $t=(\sigma^{+}+\sigma^{-})/2$ is in the common chart and the interval is measured from the intersection of the ingoing shockwave with the conformal boundary, in units of $c=1$. It follows that, in large mass limit, the evaporation time in the DR5DCS model scales as $\sqrt{M}$. Note that all hypersurfaces were evaluated in the limit $C_{0}=0$, because Eq.~(\ref{DR5DCS:y_sol_eq}) is valid only in this case.

\subsubsection{The radiated energy}

The subsequent step is to evaluate the total energy that has been evaporated from the black hole via Hawking radiation. Nonetheless, expressions used in the case of the asymptotically flat geometries (in both BPP and DREH models) are not applicable for an asymptotically AdS spacetime, since the metric diverges near the asymptotic boundary. Consequently, the conventional definition of energy also becomes divergent. We are therefore required to renormalize the energy expression in light of this behavior. The dilaton field scales as $\mathrm{x}=1/\epsilon$ with $\epsilon\to0$. In this limit, the metric assumes the following form:
\begin{equation}
    \mathrm{d}s^{2}=-e^{2\rho}\mathrm{d}\sigma^{+}\mathrm{d}\sigma^{-}\approx\frac{1}{\epsilon^{2}}\frac{\mathrm{d}\sigma^{+}}{\mathrm{d}\hat{\mathrm{x}}}\frac{2l}{\mathrm{F}^{-}}\mathrm{d}\hat{\mathrm{x}}^{2}\equiv-\frac{\mathrm{d}\tau^{2}}{\epsilon^{2}},
\end{equation}
where we have defined the conformal boundary time $\tau$ along the hypersurface specified in Eq.~\eqref{DR5DCS:x_i^0_q_corr}. Integrating the outward energy flux in the hatted null chart up to a fixed outgoing ray $\hat{\mathrm{x}}$ in the perturbative domain gives
\begin{align}
    E_{rad}(\hat{\mathrm{x}})&=\int_{\tau_{0}}^{\tau{(\hat{\mathrm{x}})}}\mathrm{d}\tau\left(\bigl\langle\Delta T_{--}^{(f)}\bigr\rangle-\bigl\langle\Delta T_{++}^{(f)}\bigr\rangle\right)\nonumber\\
    &=-\frac{3k\pi^{2}}{2l}\varepsilon\sqrt{\mu}\ln\left|\frac{1+{\hat{\mathrm{x}}}\sqrt{\mu}}{1-{\hat{\mathrm{x}}}\sqrt{\mu}}\right|,\label{DR5DCS:mu_rad_11}
\end{align}
The mixed stress-tensor component cancels in the outward flux. At leading order, $\mathrm{d}\tau=\mathrm{d}\hat{\sigma}^{-}$ at the conformal boundary. In evaluating the radiated energy (\ref{DR5DCS:mu_rad_11}), we note that the "$++$" component is the only nonzero diagonal component of the quantum-corrected EMT in the hatted null chart. Substituting its explicit form, $\langle\Delta T_{++}^{(f)}\rangle=-\frac{\hbar\mu}{48\pi l^{2}}$, reduces the integral to the expression defining the coordinate $\hat{\sigma}^{-}$. By introducing a $\mu$-parameter for the radiated energy up to this ray, we obtain
\begin{equation}
    \mu_{rad}(\mu_{rad}+2)=-\varepsilon\sqrt{\mu}\ln\left|\frac{1+{\hat{\mathrm{x}}}\sqrt{\mu}}{1-{\hat{\mathrm{x}}}\sqrt{\mu}}\right|.\label{DR5DCS:mu_rad_1}
\end{equation}
Obtaining the total energy emitted through evaporation requires taking the limit $\hat{\mathrm{x}}\to\hat{\mathrm{x}}_{\mathrm{E}}$. Near the endpoint, however, the perturbative framework breaks down, so this limit is not well defined. We therefore carry out all computations at fixed $\hat{\mathrm{x}}$ and prescribe that the resulting relations remain valid up to the endpoint. The following subsection applies this prescription explicitly.

\subsection{The end-state geometry}\label{Sec:end_state_geom}

The final step of formulating the quantum-corrected gravitational collapse scenario is to specify the geometry of region III of the spacetime shown in Fig.~\ref{fig:BTZ_q_corr_conformal_diagram}. In what follows, we retain the constant $C_{0}$, as our goal is to examine how the energy balance is modified throughout the evaporation process. We start by expressing the evaporating black hole solution (\ref{DR5DCS:evap_bh_rho_sol})-(\ref{DR5DCS:evap_bh_x_sol}) in terms of the dilaton field and the $\hat{\mathrm{x}}$ coordinate:
\begin{widetext}
    \begin{align}
        \mathrm{F}^{+}\mathrm{F}^{-}e^{2\rho}&=-\mathrm{x}^{2}+\hat{\mu}+\frac{\varepsilon C_{0}}{\mu+1}-\frac{\varepsilon}{\hat{\mu}+1}\left[\frac{\mathrm{x}^{2}+\hat{\mu}}{4\sqrt{\hat{\mu}}}\ln\left|\frac{\mathrm{x}-\sqrt{\hat{\mu}}}{\mathrm{x}+\sqrt{\hat{\mu}}}\right|-\frac{\mathrm{x}}{2}\right],\label{HHR1}\\
        \frac{\hat{\sigma}}{l}&=\frac{1}{2\sqrt{\hat{\mu}}}\ln\left|\frac{\mathrm{x}-\sqrt{\hat{\mu}}}{\mathrm{x}+\sqrt{\hat{\mu}}}\right|-\frac{\varepsilon}{4(\hat{\mu}+1)}\left[\frac{1}{4\hat{\mu}}\ln^{2}\left|\frac{\mathrm{x}-\sqrt{\hat{\mu}}}{\mathrm{x}+\sqrt{\hat{\mu}}}\right|+\frac{1}{\mathrm{x}^{2}-\hat{\mu}}\right]+\varepsilon\left(\frac{(\hat{\mu}+1)C}{\hat{\mu}}-\frac{1}{2\sqrt{\hat{\mu}}}\ln\left|\frac{\mathrm{x}-\sqrt{\hat{\mu}}}{\mathrm{x}+\sqrt{\hat{\mu}}}\right|\right)\mathcal{D}_1(\mathrm{x}),\label{HHR2}
    \end{align}
\end{widetext}
where we have introduced a running $\mu$-parameter:
\begin{equation}
    \hat{\mu}(\hat{\mathrm{x}})=\mu\left(1+\frac{\varepsilon}{2(\mu+1)\sqrt{\mu}}\ln\left|\frac{1+\hat{\mathrm{x}}\sqrt{\mu}}{1-\hat{\mathrm{x}}\sqrt{\mu}}\right|\right).\label{run_mu}
\end{equation}
In Eq.~\eqref{HHR2}, we evaluate $\mathcal{D}_1$ at $\hat{\mu}$ and keep the inherited constant $C=C_0/(\mu+1)$ from Eq.~\eqref{C_sol} fixed. For $C_0=0$, we continue the outgoing-coordinate relation \eqref{DR5DCS:y_sol_eq} to the endpoint selected by Eq.~\eqref{DR5DCS:x_AH_q_corr} and use it to evaluate $\hat\mu_{\mathrm E}$.
\begin{align}
        \hat{\mu}_{\mathrm{E}}&=\mu\left[1+\frac{\varepsilon}{\mu+1}\frac{1}{\sqrt{\mu}}\mathcal{J}\left(-\frac{1}{\hat{\mathrm{x}}_{\mathrm{E}}\sqrt{\bar{\mu}}}\right)\right]\nonumber\\
        &=\mu\left[1+\frac{\varepsilon}{\mu+1}\left(\ln\delta_{\mathrm{E}}+\frac{1}{\sqrt{\tilde{\mu}}_{\mathrm{E}}}\mathcal{J}(0)\right)\right]\nonumber\\
        &=-\frac{\varepsilon}{\mu+1}\left(\sqrt{\mu}+C_{0}\right),\label{mu_E_sol}
\end{align}
where we have used $f(0)=\frac{1}{2}\left(\frac{\varepsilon}{2(\mu+1)\sqrt{\mu}}\right)^{2}$, which implies $\mathcal{J}(0)=\frac{\varepsilon}{4(\mu+1)\sqrt{\mu}}=\mathcal{O}(\varepsilon)$. Consequently, the contribution of $\mathcal{J}(0)$ to $\hat\mu_{\mathrm E}$ is $\mathcal{O}(\varepsilon^{3/2})$ and can be dropped at first order. In the second line we substitute the expression for $\delta_{\mathrm{E}}$ from Eq.~(\ref{DR5DCS:delta_E}). It follows that $\hat{\mu}_{\mathrm{E}}$ is a first-order quantity in the perturbation theory. For the energy balance at fixed $C_0\ne0$, we formally extend this prescription by retaining the $C_0$-dependent shift in Eq.~\eqref{DR5DCS:delta_E} and expect $\hat\mu_{\mathrm E}$ to remain of order $\varepsilon$. Hence, the limit $\hat{\mu}_{\mathrm{E}}\to0$ can safely be taken in the first-order contributions of Eqs.~(\ref{HHR1})–(\ref{HHR2}) evaluated on the hypersurface $\hat{\mathrm{x}}=\hat{\mathrm{x}}_{\mathrm{E}}$, which separates regions II and III in Fig.~\ref{fig:BTZ_q_corr_conformal_diagram}. Implementing this limit gives:

\begin{equation}
    \begin{aligned}
        \mathrm{F}^{+}\mathrm{F}^{-}e^{2\rho}&=-\mathrm{x}^{2}+\varepsilon\mathrm{x}+\hat{\mu}_{\mathrm{E}}+\frac{\varepsilon C_{0}}{\mu+1},\\
        \frac{\hat{\sigma}}{l}&=-\frac{1}{\mathrm{x}}-\frac{\varepsilon}{2\mathrm{x}^{2}}-\frac{\hat{\mu}_{\mathrm{E}}+\frac{\varepsilon C_{0}}{\mu+1}}{3\mathrm{x}^{3}}.
    \end{aligned}\label{DR5DCS:q_corr_collapse:region_III_sol}
\end{equation}
Since no further coordinate transformation is allowed as the $\hat{\mathrm{x}}=\hat{\mathrm{x}}_{\mathrm{E}}$ hypersurface is traversed, the geometry in region III is described by the solution (\ref{DR5DCS:q_corr_collapse:region_III_sol}). We can directly observe that this corresponds to the quantum-corrected AdS vacuum solution (\ref{DR5DCS:q_corr_AdS_vacuum}) for a particular choice of the constant $C_{f}$:
\begin{equation}
    \varepsilon C_{f}=\hat{\mu}_{\mathrm{E}}+\frac{\varepsilon C_{0}}{\mu+1}=-\frac{\varepsilon\sqrt{\mu}}{\mu+1}\Longrightarrow C_{f}=-\frac{\sqrt{\mu}}{\mu+1}.\label{C_f_sol}
\end{equation}
Consequently, in direct analogy with the BPP model, the resulting geometry is independent of the particular choice of the initial geometry. We emphasize that we have not taken the limit $\mu\to0$ in the terms containing the constant $C_{0}$, as $C_{0}$ contributes to the constant $C$ in region II (\ref{C_sol}), and therefore must remain fixed.

Finally, we need to determine whether a thunderpop emerges from the end-point of the evaporation. Integrating the “$--$" Equation from Eqs.~(\ref{DR5DCS_Eq1}) across the dividing hypersurface $\hat{\mathrm{x}}=\hat{\mathrm{x}}_{\mathrm{E}}$ yields:
\begin{equation}
    \left[\left(\mathrm{x}^{2}+1-\frac{1}{2}l^{2}\left(\nabla\mathrm{x}\right)^{2}\right)\partial_{-}\mathrm{x}+\varepsilon\partial_{-}\rho\right]^{>}_{<}=-\frac{\Delta M}{6k\pi^{2}\mathrm{F}^-{}}\bigg{|}_{\hat{\mathrm{x}}_{\mathrm{E}}},
\end{equation}
where "$>$" designates region III, while "$<$" designates region II. The energy carried outward by the shockwave is denoted by $\Delta M$. Inserting the solutions (\ref{DR5DCS:evap_bh_rho_sol})-(\ref{DR5DCS:evap_bh_x_sol}) and (\ref{DR5DCS:q_corr_collapse:region_III_sol}) gives the following
\begin{widetext}
    \begin{equation}
        -\frac{2\Delta Ml}{3k\pi^{2}}=-\hat{\mu}_{\mathrm{E}}\left(\hat{\mu}_{\mathrm{E}}+2\right)+2\varepsilon(C_{f}-C_{0})+\varepsilon\sqrt{\hat{\mu}_{\mathrm{E}}}\ln\left|\frac{\mathrm{x}-\sqrt{\hat{\mu}_{\mathrm{E}}}}{\mathrm{x}+\sqrt{\hat{\mu}_{\mathrm{E}}}}\right|+\frac{\varepsilon}{\hat{\mu}_{\mathrm{E}}+1}(\mathrm{x}^{2}+\hat{\mu}_{\mathrm{E}}+2)\left[\frac{\mathrm{x}^{2}-\hat{\mu}_{\mathrm{E}}}{4\sqrt{\hat{\mu}_{\mathrm{E}}}}\ln\left|\frac{\mathrm{x}-\sqrt{\hat{\mu}_{\mathrm{E}}}}{\mathrm{x}+\sqrt{\hat{\mu}_{\mathrm{E}}}}\right|+\frac{\mathrm{x}}{2}\right].
    \end{equation}
\end{widetext}
At fixed $\hat{\mathrm{x}}$, the inherited shift $\varepsilon C$ contributes $2\varepsilon(\mu+1)C=2\varepsilon C_0$ to the region-II mass. By taking the same continued small-$\hat{\mu}$ limit at fixed $\mathrm{x}>0$ in the $\mathrm{x}$-dependent terms, this equation simplifies to:
\begin{equation}
     -\hat{\mu}_{\mathrm{E}}\left(\hat{\mu}_{\mathrm{E}}+2\right)+2\varepsilon(C_{f}-C_{0})=-\frac{2\Delta Ml}{3k\pi^{2}}.\label{JJR1}
\end{equation}
At fixed $\hat{\mathrm{x}}$ in the perturbative domain, we use Eq.~\eqref{run_mu} to expand $\hat\mu(\hat\mu+2)$ to first order in $\varepsilon$. This yields
\begin{equation}
    \hat{\mu}\left(\hat{\mu}+2\right)=\mu(\mu+2)+\varepsilon\sqrt{\mu}\ln\left|\frac{1+\hat{\mathrm{x}}\sqrt{\mu}}{{1-\hat{\mathrm{x}}\sqrt{\mu}}}\right|.\label{muq1}
\end{equation}
At fixed $\hat{\mathrm{x}}$ in the perturbative domain, we combine Eqs.~\eqref{DR5DCS:mu_rad_11}--\eqref{DR5DCS:mu_rad_1} and \eqref{muq1} to eliminate the common logarithm. We then prescribe that the resulting mass--flux relation holds on the endpoint ray $\hat{\mathrm{x}}=\hat{\mathrm{x}}_{\mathrm{E}}$, giving
\begin{equation}
    \hat{\mu}_{\mathrm{E}}\left(\hat{\mu}_{\mathrm{E}}+2\right)=\mu(\mu+2)-\mu_{rad}(\mu_{rad}+2),\label{muq2}
\end{equation}
 Combining Eqs.~\eqref{JJR1} and \eqref{muq2} then gives the following energy balance relation
\begin{equation}
    \mu(\mu+2)=\mu_{rad}(\mu_{rad}+2)+2\varepsilon(C_{f}-C_{0})+\frac{2\Delta Ml}{3k\pi^{2}}.\label{DR5DCS:energy_balance}
\end{equation}
The mass of the initial shockwave, $M \sim \mu(\mu + 2)$, together with the mass constant of the pre-collapse geometry, $2\varepsilon C_{0}$, is equal to the sum of the radiated energy, $E_{\text{rad}} \sim \mu_{\text{rad}}(\mu_{\text{rad}} + 2)$, the mass constant of the final geometry, $2\varepsilon C_{f}$, and the energy $\Delta M$, carried away by the outgoing shockwave (thunderpop) that emerges from the endpoint of the evaporation. This is the endpoint energy balance under the continuation prescription. Therefore, we infer that energy is conserved in the dimensionally reduced model of 5D Chern–Simons gravity.

Substituting the matching condition from Eq.~\eqref{C_f_sol} into the jump condition \eqref{JJR1} gives the thunderpop energy.
\begin{equation}
    \Delta M=\frac{3k\pi^{2}}{2l}\left(\frac{2\varepsilon\mu C_{0}}{\mu+1}+\hat{\mu}_{\mathrm{E}}^{2}\right).\label{DR5DCS:thunderpop_mass}
\end{equation}
The first term comes from retaining $2\varepsilon C_0$ in the continued jump. For the physical initial state, we set $C_0=0$. Since $\hat{\mu}_{\mathrm{E}}$ is a quantity of $\mathcal{O}(\varepsilon)$ order, the second term in Eq.~(\ref{DR5DCS:thunderpop_mass}) is not reliable within the first-order perturbative expansion. This implies that there is no thunderpop within the first order, the same result as in the DREH model \cite{DREH2}. Determining whether a thunderpop occurs at higher order and what sign its energy would have requires a calculation beyond first order.

The resulting geometry matches one of the static, quantum-corrected AdS vacuum solutions (\ref{DR5DCS:q_corr_AdS_vacuum}), characterized by $t_{\pm}(\hat{\sigma}^{\pm})=0$. Therefore, although there is no discontinuity in the coordinate transformations across $\hat{\mathrm{x}}=\hat{\mathrm{x}}_{E}$, the quantum state nonetheless transitions from $|0,\sigma\rangle$ to $|0,\hat{\sigma}\rangle$.

\subsubsection{Prescription for determining the end-state}

We now outline the prescription for determining the end-point of the evaporation and the emergent end-state geometry. An explicit prescription is needed because the perturbative framework fails near the endpoint. Since $l\mathrm{x}$ is the five-dimensional areal radius, the singularity is still located at $\mathrm{x}_{\mathrm{{S}}}=0$. We first find the apparent horizon by solving $\partial_{+}\mathrm{x}=0$. The derivative is obtained by direct integration and is therefore well defined along the classical horizon, unlike the tortoise coordinate. We accordingly assume that the expression for the apparent horizon can be continued up to the endpoint. We then define the endpoint as the intersection of the apparent horizon and the singularity. This intersection determines $\delta_{\mathrm{E}}$, after which we use the definition of the tortoise coordinate to obtain $\hat{\mathrm{x}}_{\mathrm{E}}$.

To determine the evaporated energy, we integrate the outward flux along the AdS boundary from the intersection of the ingoing shockwave with the AdS boundary, $\hat{\mathrm{x}}=0$, up to a fixed outgoing ray $\hat{\mathrm{x}}$ in the perturbative domain. Because the perturbative framework breaks down near the endpoint, we combine the flux and mass expressions at fixed $\hat{\mathrm{x}}$ and then continue the resulting mass--flux relation in Eq.~\eqref{muq2} to the endpoint.

We use the same strategy to probe the end-state geometry. The hypersurface separating regions II and III is null and lies at $\hat{\mathrm{x}}=\hat{\mathrm{x}}_{\mathrm{E}}$. We introduce a running horizon parameter $\hat{\mu}(\hat{\mathrm{x}})$ to express the metric and the tortoise coordinate in terms of $\mathrm{x}$ and $\hat{\mathrm{x}}$. We then show that the parameter is of order $\mathcal{O}(\varepsilon)$ on the separating hypersurface, which allows us to take the limit $\hat{\mu}_{\mathrm{E}}\to0$ in the first-order correction. The resulting solution is the AdS vacuum in $\hat{\sigma}$ coordinates with a specific mass constant $C_{f}$.

From the “$--$” equation of motion, we obtain the junction condition across a hypersurface of constant $\hat{\mathrm{x}}$ and extend it to the endpoint by taking $\hat{\mu}_{\mathrm{E}}\to0$. This gives the endpoint energy balance in Eq.~\eqref{DR5DCS:energy_balance} under the continuation prescription. In the intermediate steps, we work at fixed $\hat{\mathrm{x}}$ before extending the results to the boundary between regions II and III.

\section{Summary and outlook}\label{Sec:conclusions}

In this paper, we study a two-dimensional dilaton gravity model obtained by reducing the five-dimensional Chern–Simons action on a 3-sphere. After deriving the reduced action, we analyze the vacuum equations of motion and show that their solutions fall into two branches. In the first branch, the vacuum solutions form a static family that describes two-dimensional BTZ black holes for $\mu>0$, so a version of Birkhoff’s theorem holds in this sector of the DR5DCS model. In the second branch, the dilaton can be chosen arbitrarily. This freedom may reflect residual gauge freedom in the full 5DCS theory.  In addition, we construct a classical gravitational collapse scenario and derive an expression for the mass of the black hole with the massless spacetime corresponding to $\mu=0$.

Next, we include quantum corrections through the one-loop exact Polyakov-Liouville action. We derive two asymptotically AdS solutions: the Boulware vacuum and the eternal black hole associated with the Hartle-Hawking vacuum. For the Boulware solution with $\mu>0$, the expansion breaks down at the classical horizon. Thus, there is no regular first-order shift of that horizon, suggesting that the quantum corrections remove the classical horizon. The eternal black hole has a regular horizon through first order. In both solutions, the two-dimensional scalar curvature remains at the AdS value through first order. The two solutions, therefore, describe patches of AdS geometry distinguished by their boundaries. Because the dilaton serves as the radial coordinate in five dimensions, we regard the locus at which the five-dimensional areal radius $l\mathrm{x}$ vanishes as a genuine black hole singularity. We then calculate the surface gravity of the eternal black hole and find that its first-order correction lowers the Hawking temperature at fixed $\mu$.

We then turn to the evaporating black hole. At past infinity, the spacetime corresponds to the quantum-corrected AdS vacuum. The collapsing matter takes the form of an infalling shock wave that produces a singularity when it reaches the spacetime boundary. We calculate the evaporating black hole metric perturbatively and locate the endpoint by continuing the squared apparent-horizon radius in Eq.~\eqref{DR5DCS:x_AH_q_corr} to its first zero at $\mathrm{x}_{\mathrm{S}}=0$. This endpoint exhibits the same type of nonanalytic dependence on $\hbar$ as in the BPP \cite{BPPcolaps} and DREH \cite{DREH2} models. Under this prescription, the leading evaporation time measured in the common-chart time $t$ scales as $t_\mathrm{E}\propto\sqrt{M}$ at large mass. The two-dimensional scalar curvature remains regular even for the evaporating black hole solution, which likewise corresponds to a patch of AdS spacetime through first order in the perturbative domain. 

Although the perturbative description breaks down near the endpoint, the prescribed continuation allows us to match the metric and dilaton to a static quantum-corrected AdS$_2$ vacuum. Continuing the mass--flux relation in Eq.~\eqref{muq2}, derived at fixed $\hat{\mathrm{x}}$, gives the endpoint balance in Eq.~\eqref{DR5DCS:energy_balance}. For the massless initial state, there is no first-order thunderpop. Through first order, the radiated energy equals the shockwave energy plus the magnitude of the negative final mass contribution. The existence and sign of a higher-order thunderpop remain open.

This work represents the first step in a broader research program aimed at characterizing dimensionally reduced 5DCS theory. A natural next step is to carry out a more general reduction that accommodates nonzero torsion, since 5DCS theory is known to admit black hole solutions with torsion hair \cite{andrianopoli2026}. The resulting theory should provide a framework for constructing a range of solutions, including black holes with torsion, cosmologies with and without torsion, torsional stars, and others. The one-loop-exact PL quantum corrections could then be used to determine the semiclassical corrections to these solutions and study how they affect their behavior.

A second direction is to investigate the entanglement entropy of black holes in these theories. For both the Riemannian eternal black hole and the evaporating black hole presented here, a key question is whether the fine-grained entropy of radiation collected in the bath follows the Page curve. The same question arises for solutions of the full DR5DCS theory with torsion, but it is more difficult to answer because no Ryu–Takayanagi formula is available for geometries with nonzero torsion. Studying these solutions may therefore help clarify how the “island rule” should be modified in the presence of torsion.\\

{\bf Acknowledgments}
The work of S.\Dj. is supported by the funding provided by the Faculty of Physics, University of Belgrade through Grant No. 451-03-33/2026-03/200162, awarded by the Ministry of Science, Technological Development, and Innovations of the Republic of Serbia. S.\Dj. is grateful to Ana \Dj or\dj evi\'c (University of Belgrade) for preparing the figures in this paper. The author acknowledges that this research originated within the HINT project: "Towards a Holographic Description of Noncommutative Spacetime: Insights from Chern-Simons Gravity, Black Holes, and Quantum Information Theory". Although all calculations were performed by hand, ChatGPT 6.2 Astra was used to check them and to review the manuscript prior to submission.

\bibliography{Reference1}
\appendix
\setcounter{figure}{0}
\renewcommand{\thefigure}{A\arabic{figure}}
\renewcommand{\theHfigure}{A\arabic{figure}}
\section*{APPENDIX}
\section{Conformal diagram of the maximally extended BTZ black hole}\label{Sec:DR5DCS:conf_diag_BTZ}

Here, we review the standard construction of the conformal diagram for the BTZ black hole, which corresponds to the $\mu>0$ solution of the RI branch in the DR5DCS model. The metric in the static coordinates and the tortoise coordinate are given in Eq.~\eqref{RI}. For convenience, we reproduce it here:
\begin{equation}
    \Lambda=-\left(\mathrm{x}^{2}-\mu\right),\hspace{5mm}\frac{\sigma}{l}=\frac{1}{2\sqrt{\mu}}\ln\left|\frac{\mathrm{x}-\sqrt{\mu}}{\mathrm{x}+\sqrt{\mu}}\right|.\label{tytq}
\end{equation}
In the exterior, we work in the Eddington–Finkelstein gauge, so the solution is characterized by RI$(-1,1,\mu)$. The first step toward obtaining the maximally extended geometry is to introduce Kruskal coordinates \cite{Kerol}. These coordinates are regular at the horizons and are therefore defined using the surface gravity (\ref{surface_garivity_deff}). Therefore, the Kruskal coordinates are given by
\begin{equation}
    |\kappa x^{\pm}|=e^{\pm\kappa\sigma^{\pm}},\hspace{5mm}\kappa l=\sqrt{\mu},\label{KKK1}
\end{equation}
where the choice of sign depends on the patch of the spacetime. All four sign choices are permitted. We now directly perform the conformal coordinate transformation that compactifies the spacetime,
\begin{equation}
    \mathrm{x}^{+}=\arctan(\kappa x^{+}),\hspace{5mm}\mathrm{x}^{-}=\arctan(\kappa x^{-}).\label{DR5DCS:confining_coords}
\end{equation}

We start by identifying the horizons in the diagram. As already noted, they occur where $\Lambda = 0$, or equivalently $\mathrm{x}_{\mathrm{H}} = \sqrt{\mu}$. Hence, we obtain:
\begin{equation}
    \sigma_{\mathrm{H}}\to-\infty\hspace{2mm}\Longrightarrow\hspace{2mm}x^{+}x^{-}=0\hspace{2mm}\Longrightarrow\hspace{2mm}\mathrm{x}^{+}\mathrm{x}^{-}=0.
\end{equation}
For region I, the future horizon is $x^-=0$ with $x^+>0$, and the past horizon is $x^+=0$ with $x^-<0$. They meet at the bifurcation point $x^+=x^-=0$.

We now focus on region I, where $x^{+}>0$ and $x^{-}<0$. As in the usual case, this region describes the exterior of the black hole, or the outer universe. However, the AdS asymptotics modify the asymptotically flat structure of this spacetime patch. From Eq.~\eqref{tytq} we infer that spatial infinity $\mathrm{x}\to\infty$ is now associated with $\sigma=0$, in contrast to the asymptotically flat case where $\sigma\to\infty$. This significantly alters the conformal diagram. The $\sigma=0$ hypersurface reduces to $\kappa^{2}x^{+}x^{-}=-1$ in the Kruskal coordinates, which translates to
\begin{equation}
    \tan\left(\mathrm{x}^{+}\right)\tan\left(\mathrm{x}^{-}\right)=-1\hspace{2mm}\Longrightarrow\hspace{2mm}\mathrm{x}^{+}-\mathrm{x}^{-}=\frac{\pi}{2}.
\end{equation}
in the confining coordinates (\ref{DR5DCS:confining_coords}).

\begin{figure}[htbp]
    \includegraphics[width=0.48\textwidth]{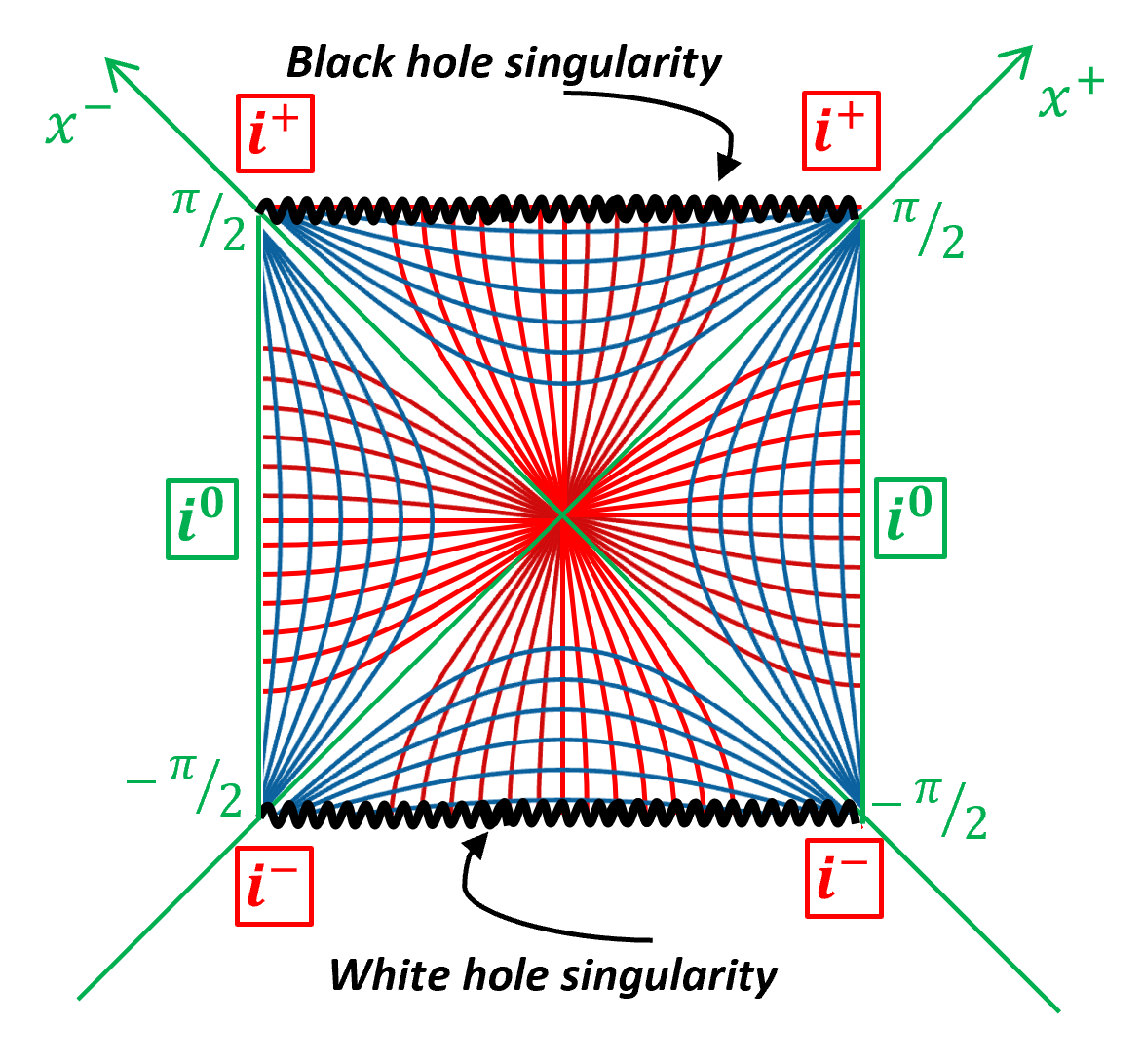}
    \caption{Penrose diagram for the BTZ black hole. Constant-time slices are drawn in red, whereas hypersurfaces of constant $\mathrm{x}$ are shown in blue. Spatial infinity and the event horizons are indicated by green lines, and the singularity is represented by a wavy black line. Thus, the entire causal structure is readily visualized.}\label{fig:BTZ_eternal_diagram}
\end{figure}

The line labeled $i^{0}$ in Fig.~\ref{fig:BTZ_eternal_diagram} represents the timelike AdS conformal boundary. Constant-time hypersurfaces appear as straight lines emanating from the bifurcation point $(0,0)$, while lines of constant $\mathrm{x}$ correspond to hyperbolae in the Kruskal coordinates:
\begin{equation}
    \begin{aligned}
        &t=\text{const.}\hspace{2mm}\Longrightarrow\hspace{2mm}\frac{x^{+}}{x^{-}}=\text{const.},\\
        &\mathrm{x}=\text{const.}\hspace{2mm}\Longrightarrow\hspace{2mm}x^{+}x^{-}=\text{const.}
    \end{aligned}
\end{equation}

With this, region I is completely specified. Region II, defined by $x^{+}>0$ and $x^{-}>0$, extends to the singularity at $\mathrm{x}=0$, and therefore corresponds to the black hole interior. From Eq.~\eqref{tytq} we also obtain $\sigma=0$ at the singularity. In the Kruskal coordinates it reads $\kappa^{2}x^{+}x^{-}=1$, which translates to
\begin{equation}
    \tan\left(\mathrm{x}^{+}\right)\tan\left(\mathrm{x}^{-}\right)=1\hspace{2mm}\Longrightarrow\hspace{2mm}\mathrm{x}^{+}+\mathrm{x}^{-}=\frac{\pi}{2}.
\end{equation}
in the confining coordinates (\ref{DR5DCS:confining_coords}). Below the horizon, $\Lambda>0$. In Kruskal coordinates, constant-$t$ rays are timelike and constant-$\mathrm{x}$ hyperbolae are spacelike.

To fully construct the maximally extended solution, we must also analyze the remaining two regions corresponding to the other two sign conventions in Eq.~\eqref{KKK1}. By following an analogous procedure, we recover the standard behavior. Region III ($x^{+}<0$ and $x^{-}>0$) represents the second exterior universe, while region IV ($x^{+}<0$ and $x^{-}<0$) corresponds to the white-hole region. The two-dimensional metric is locally AdS$_2$ and is regular at $\mathrm{x}=0$, with $R=-2/l^2$. The metric--dilaton solution ends there because $\mathrm{x}>0$. In the five-dimensional lift, Eq.~\eqref{scalar_curv} gives \[\mathcal{R}=-\frac{20}{l^2}+6\frac{\mu+1}{l^2\mathrm{x}^2},\] which diverges as $\mathrm{x}\to0$. In three-dimensional nonrotating BTZ solution, the singularity at $\mathrm{x}=0$ arises from the quotient of locally AdS$_3$ spacetime \cite{BTZ2}. The full Penrose diagram is displayed in Fig.~\ref{fig:BTZ_eternal_diagram}. 

An outgoing radial null ray emitted at $\mathrm{x}_0>\sqrt{\mu}$ reaches the AdS boundary in a finite interval $\Delta t$ of Killing time. Along the ray, $\mathrm{d}t=\mathrm{d}\sigma$, so $\Delta t=-\sigma(\mathrm{x}_0)$. Therefore, we get
\begin{equation}
    \Delta t=\frac{l}{2\sqrt{\mu}}\ln\left|\frac{{\mathrm{x}_{0}}+\sqrt{\mu}}{\mathrm{x}_{0}-\sqrt{\mu}}\right|.
\end{equation}
Field evolution requires boundary conditions at the timelike AdS boundary. One option is to use reflecting boundary conditions; another is to use transparent boundary conditions. Reflecting conditions correspond to the fluxless solution, whereas transparent conditions must be imposed in the presence of Hawking radiation.
\section{Polyakov-Liouville quantum corrections}\label{App:PL}

To study semiclassical effects of quantum gravity, like Hawking radiation, it is necessary to account for the back-reaction of quantum fields on the classical geometry. This is achieved by adding the Polyakov–Liouville action \cite{Polyakov}, which represents the 1-loop effective action of a two-dimensional massless scalar field, namely:
\begin{equation}
e^{\frac{i}{\hbar}S_{\mathrm{PL}}}=\int\mathcal{D}\chi e^{\frac{i}{\hbar}\int\mathrm{d}^{2}x\sqrt{-g}\left(-\frac{1}{2}(\nabla \chi)^{2}\right)},   
\end{equation}
After computing this Gaussian functional integral, we arrive at:
\begin{align}\label{SPL}
S_{\text{PL}}=-\frac{\hbar}{96\pi}\int\de^{2}x\int&\de^{2}x'\sqrt{-g(x)}\sqrt{-g(x')}\nonumber \\
&\times R(x)G(x,x')R(x'),
\end{align}
Here, $G(x,y)$ denotes the Green’s function of the massless Klein–Gordon equation in a curved (1+1)-dimensional spacetime, defined by \[\Box_{x} G(x,y) = \frac{1}{\sqrt{-g(x)}} \delta^{(2)}(x - y).\]  
A striking feature of this action is that it is 1-loop exact. In the form given above, the action is manifestly nonlocal. However, one can render it local by introducing an auxiliary scalar field $\psi$, in terms of which the action becomes:
\begin{equation}
    S_{PL}=-\frac{\hbar}{96\pi}\int d^{2}x\sqrt{-g}\left[2R\psi+(\nabla\psi)^{2}\right],
\end{equation}
which is on-shell equivalent to Eq.~(\ref{SPL}), up to boundary terms and with the boundary conditions for $\psi$ matched to those of $G$. The field equation of the auxiliary field is as follows:
\begin{equation}
\Box\psi=R.\label{EoM:psi}
\end{equation}
\noindent By varying the action with respect to the metric we obtain the following energy-momentum tensor of the quantum fields:
\begin{align} \label{TEIpolja}
\langle\Delta T_{\mu\nu}^{(f)}\rangle&=\frac{-2}{\sqrt{-g}}\frac{\delta S_{\text{PL}}}{\delta g^{\mu\nu}}
=\frac{\hbar}{48\pi} \Bigg[-2\nabla_{\mu}\nabla_{\nu}\psi\nonumber\\
&+\nabla_{\mu}\psi\nabla_{\nu}\psi
+g_{\mu\nu}\left(2\Box\psi-\frac{1}{2}(\nabla\psi)^{2}\right)\Bigg].
\end{align}
It corresponds to the expectation value of the quantum energy-momentum tensor operator. The limitation of this approach is that it requires the introduction of an additional field. However, Eq.~(\ref{EoM:psi}) can be readily solved once we substitute Eq.~(\ref{2D_Cristofel}) into it:
\begin{equation}
    \psi=-2\rho+f_{+}(x^{+})+f_{-}(x^{-}),\label{2D_dil_grav:axillary_psi_sol}
\end{equation}
where $f_{\pm}$ represent a set of arbitrary functions. Using this result, the energy-momentum tensor is given by:
\begin{equation}
    \begin{aligned}
        \langle\Delta T^{f}_{\pm\pm}\rangle&=\frac{\hbar}{12\pi}\bigg{[}\partial^{2}_{\pm}\rho-\left(\partial_{\pm}\rho\right)^{2}-t_{\pm}(x^{\pm})\bigg{]},\\
        \langle\Delta T^{f}_{+-}\rangle&=-\frac{\hbar}{12\pi}\partial_{+}\partial_{-}\rho,
        \end{aligned}\label{tei}
\end{equation}
where $t_{\pm}(x^{\pm})=\frac{1}{2}\partial_{\pm}^{2}f_{\pm}-\frac{1}{4}(\partial_{\pm}f_{\pm})^{2}$ is a function related to the state of the quantum fields. 
Under a conformal coordinate transformation $y^{\pm}=y^{\pm}(x^{\pm})$ the energy-momentum tensor changes according to (we only consider the quantum correction):
\begin{equation}
\langle\Delta T^{(f)}_{\pm\pm}(y)\rangle=\left(\frac{d x^{\pm}}{d y^{\pm}}\right)^{2}\langle\Delta T^{(f)}_{\pm\pm}(x)\rangle.    
\end{equation}
For the conformal factor $\rho$, on the other hand, we have the following transformation law:
\begin{equation}
\rho(y)=\rho(x)-\frac{1}{2}\ln\left|\frac{d y^{+}}{d x^{+}}\frac{d y^{-}}{d x^{-}}\right|. \end{equation}
These give the transformation law for $t_{\pm}$:
\begin{equation}\label{t_change}
t_{\pm}(y^{\pm})=\left(\frac{d x^{\pm}}{d y^{\pm}}\right)^{2}\left[t_{\pm}(x^{\pm})-\frac{1}{2}D_{x^{\pm}}[y^{\pm}]\right],    
\end{equation}
with the Schwarzian derivative defined by: \begin{equation}
D_{x^{\pm}}[y^{\pm}]=\frac{(y^{\pm})'''}{(y^{\pm})'}-\frac{3}{2}\left(\frac{(y^{\pm})''}{(y^{\pm})'}\right)^{2},\label{t_pm_trans}    
\end{equation}
where the derivatives are with respect to $x^{\pm}$.

The vacuum state of the quantum fields and the corresponding set of creation/annihilation operators depend on the reference frame, i.e., on the coordinate system. If we introduce normal ordering of the energy-momentum operator for one choice of the vacuum state $\vert 0; x\rangle$, say in the coordinate system $x^{\pm}$, the energy-momentum operator can be decomposed as:
\begin{equation}\label{separation}
\hat{T}^{(f)}_{\pm\pm}(x^{\pm})=:\hat{T}^{(f)}_{\pm\pm}(x^{\pm}):+\langle 0;x\vert\hat{T}^{(f)}_{\pm\pm}(x^{\pm})\vert 0;x\rangle.     
\end{equation}
The transformation law for the normally ordered part is given by
\begin{equation}\label{normal}
:\hat{T}^{(f)}_{\pm\pm}(y^{\pm}):=\left(\frac{d x^{\pm}}{d y^{\pm}}\right)^{2}\left[:\hat{T}^{(f)}_{\pm\pm}(x^{\pm}):+\frac{\hbar}{24\pi}D_{x^{\pm}}[y^{\pm}]\right].     
\end{equation}
Comparing (\ref{t_change}), (\ref{separation}) and (\ref{normal}), we can establish the following relationship:
\begin{equation}
    \langle:\hat{T}^{(f)}_{\pm\pm}(x^{\pm}):\rangle=-\frac{\hbar}{12\pi} t_{\pm}(x^{\pm}), 
\end{equation}
which provides an interpretation for the quantity $t_{\pm}$. Here normal ordering is defined relative to $\vert0;x\rangle$, while the expectation value is taken in the state encoded by $t_{\pm}$. In $\vert0;x\rangle$, the normal-ordered expectation value vanishes and $t_{\pm}=0$; the full renormalized EMT need not vanish because the geometric terms in Eq.~\eqref{tei} remain.
The quantity $\varepsilon\propto \frac{\hbar}{12\pi}$ serves as a natural expansion parameter in perturbation theory. 

After inserting the metric ansatz (\ref{Konformni_gauge}), the functions $t_{\pm}(x^{\pm})$ transform to the Eddington–Finkelstein coordinates, due to the appearance of the coordinate transformation functions $\mathrm{F}^{\pm}$:
\begin{align}
    &\left(\partial_{\pm}\rho\right)^{2}-\partial^{2}_{\pm}\rho+t_{\pm}(x^{\pm})=\frac{1}{4}\left(\partial_{\pm}\ln{{|}\mathrm{F}^{\pm}{|}}\right)^{2}+\frac{1}{2}\partial_{\pm}^{2}\ln{{|}\mathrm{F}^{\pm}{|}}\nonumber\\
    &+t_{\pm}(x^{\pm})+\left(\frac{\lambda}{2\mathrm{F}^{\pm}}\right)^{2}\mathcal{F}=\frac{t_{\pm}(\sigma^{\pm})}{\mathrm{F}^{\pm2}}+\left(\frac{\lambda}{2\mathrm{F}^{\pm}}\right)^{2}\mathcal{F}.\label{medju}
\end{align}
where $\mathcal{F}=\mathcal{F}[\mathrm{x}]$ is a model specific function of the dilaton field. In case of the DR5DCS model, it is given in Eq.~\ref{123}.

\end{document}